\documentclass[%
reprint,
showkeys,
superscriptaddress,
preprintnumbers,
nofootinbib,
amsmath,amssymb,
aps,
prd,
floatfix,
]{revtex4-2}
\usepackage{afterpage}
\usepackage{subfigure}
\usepackage{rotating}
\usepackage{booktabs}
\usepackage{graphicx}
\usepackage{dcolumn}
\usepackage{bm}
\usepackage{float}
\usepackage{amsmath}
\usepackage{natbib}
\usepackage{hyperref}
\usepackage[T1]{fontenc}

\usepackage{xcolor}

\hypersetup{
    colorlinks = true,
    allcolors = blue,
}

\newcommand{\dd}{\mathrm d}
\newcommand{\ord}{\mathcal O}
\newcommand{\Kerr}{\bar g}

\def\be{\begin{equation}}
\def\ee{\end{equation}}
\def\bag{\begin{aligned}}
\def\eag{\end{aligned}}
\def\bea{\begin{eqnarray}}
\def\eea{\end{eqnarray}}
\def\ba{\begin{array}}
\def\ea{\end{array}}

\def\bc{\begin{center}}
\def\ec{\end{center}}

\begin{document}

\title{Accretion Flow and Black Hole Images in Cubic Gravity}
\author{Yu Song}
\affiliation{Shanghai Astronomical Observatory, Chinese Academy of Sciences, Shanghai 200030, P. R. China}

\author{Hanlin Song}
\email{songhanlin@imech.ac.cn}
\affiliation{Center for Gravitational Wave Experiment, National Microgravity Laboratory, Institute of Mechanics, Chinese Academy of Sciences, Beijing 100190, China}

\author{Yehui Hou}
\affiliation{Tsung-Dao Lee Institute, Shanghai Jiao-Tong University, Shanghai, 201210, P. R. China}

\author{Li-Fang Li}
\affiliation{Center for Gravitational Wave Experiment, National Microgravity Laboratory, Institute of Mechanics, Chinese Academy of Sciences, Beijing 100190, China}

\author{Peng Xu}
\affiliation{Center for Gravitational Wave Experiment, National Microgravity Laboratory, Institute of Mechanics, Chinese Academy of Sciences, Beijing 100190, China}
 \affiliation{Key Laboratory of Gravitational Wave Precision Measurement of Zhejiang Province, Hangzhou Institute for Advanced Study, UCAS, Hangzhou 310024, China}
 \affiliation{Taiji Laboratory for Gravitational Wave Universe (Beijing/Hangzhou), University of Chinese Academy of Sciences (UCAS), Beijing 100049, China}

\author{Ru-Sen Lu}
\affiliation{Shanghai Astronomical Observatory, Chinese Academy of Sciences, Shanghai 200030, P. R. China}
\affiliation{Key Laboratory of Radio Astronomy and Technology, Chinese Academy of Sciences, A20 Datun Road, Chaoyang District, Beijing, 100101, P. R. China}
\affiliation{Max-Planck-Institut für Radioastronomie, Auf dem Hügel 69, D-53121 Bonn, Germany}

\begin{abstract}

We investigate the images of geometrically thick, optically thin accretion disks around rotating black holes in parity-even cubic gravity.
Using an analytical metric that retains the full spin dependence at first order in the coupling parameter,
we self-consistently extend the ballistic magnetofluid model to the modified spacetime and compute the resulting images through general relativistic radiative transfer.
For small couplings, the images remain close to their Kerr counterparts.
As the positive coupling increases, a distinct dark band emerges between the bright ring and the central dark region, while the position of the bright ring changes little.
We find that this band arises from a reduced radial particle flux along near-equatorial streamlines, which lowers the emitting-region density relative to the horizon and enhances adiabatic compression during infall. For a fixed horizon temperature, this enhanced compression lowers the electron temperature in the emitting region relative to Kerr and suppresses thermal synchrotron emission.
In addition, the formation of the band depends on the thermodynamic boundary conditions of the accretion flow.
These results show that non-Kerr geometry can shape black hole images through accretion-flow thermodynamics as well as light bending.
The intensity structure inside the bright ring thus offers a complementary probe of strong-field gravity beyond conventional shadow observables.

\end{abstract}

\maketitle

\section{Introduction}

In 2019 and 2022, the Event Horizon Telescope (EHT) Collaboration released the first horizon-scale images of the supermassive black holes M87* and Sgr~A*, respectively \cite{EventHorizonTelescope:2019dse, EventHorizonTelescope:2022wkp}.
Both observations are broadly consistent with general relativistic predictions for Kerr black holes, opening a direct window into near-horizon physics and strong-field tests of gravity \cite{EventHorizonTelescope:2019ggy, EventHorizonTelescope:2022xqj}.
However, performing quantitative tests of gravity with these observations requires a detailed understanding of how black hole images form.

A black hole image depends on both the spacetime geometry and the radiative properties of the surrounding accretion flow.
Strong gravitational lensing bends light rays around the black hole,
producing a sequence of higher-order images that form the photon ring near the critical curve on the observer's screen \cite{Gralla:2019xty,Johnson:2019ljv,Hou:2022gge}.
Because the photon ring is determined primarily by the strong-field geometry,
it provides a promising probe for testing general relativity and constraining modified theories of gravity \cite{Gralla:2020srx, Staelens:2023jgr}.
Recent studies of imaging in non-Kerr spacetimes
have further shown how deviations from the Kerr geometry
affect shadows, higher-order images, and accretion-disk emission~\cite{Zhang:2023bzv,Hou:2022eev,Wan:2026lca,Allahyari:2026kfx,He:2025qmq,Li:2025awg,Zhao:2025nwi,Li:2026lca}.
However, the observed bright ring is not identical to the photon ring, as it also includes emission from the surrounding flow.
Its shape and brightness distribution thus depend on the local emissivity, the spatial distribution of the accreting matter, and radiative transfer along the line of sight \cite{Ozel:2021ayr,Younsi:2021dxe,Vincent:2022fwj}.
Reliably extracting the spacetime geometry from black hole images therefore requires a suitable model of the accretion flow.

In low-luminosity systems such as M87* and Sgr~A*,
the near-horizon accretion flow is generally modeled as a geometrically thick, optically thin plasma whose millimeter emission is dominated by thermal synchrotron radiation \cite{Yuan:2014gma, EventHorizonTelescope:2019pgp,EventHorizonTelescope:2022urf}.
The dynamics and emission of these flows are commonly studied using general relativistic magnetohydrodynamic (GRMHD) simulations or (semi-)analytic models.
Although GRMHD simulations capture the nonlinear evolution of the flow in detail,
their high computational cost makes systematic surveys of a broad parameter space difficult \cite{Chan:2014nsa,Dhruv:2024igk}.
By contrast, (semi-)analytic models use physical approximations that retain the main features of the near-horizon flow,
offering a tractable way to explore a wide range of parameters and isolate their effects on the image~\cite{Pu:2018ute,Vincent:2020dij,Chang:2024cbi,Hu:2026zpn}.

Along this line, Hou et al.~\cite{Hou} developed an analytical magnetofluid model around a rotating black hole based on the ballistic approximation.
Assuming that gravity dominates the near-horizon dynamics, they modeled the accreting matter as an ideal, adiabatic magnetofluid moving along timelike geodesics.
For conical streamlines of constant polar angle in Kerr spacetime,
they obtained analytical expressions for the particle number density, electron temperature, and magnetic field.
Building on this model, Zhang et al.~\cite{Zhang} incorporated thermal synchrotron emission and general relativistic radiative transfer
to compute millimeter images of geometrically thick accretion disks and jet funnel walls.
Such models are particularly useful for testing gravity with
horizon-scale images, which have already placed constraints on
parametrized deviations from Kerr and specific modified theories
of gravity~\cite{EventHorizonTelescope:2020qrl,
EventHorizonTelescope:2022xqj,Younsi:2021dxe}.
In extending these models beyond Kerr, it is important to account
for how the modified geometry affects both photon propagation
and the dynamics and emission of the surrounding accretion
flow~\cite{Mizuno:2018lxz,Zhang:2024jrw,Uniyal:2025uvc,Wang:2025qpv,Wan:2025gbm,Wan:2026xzs,Yan:2026gom}.

A theoretically motivated class of deviations from Kerr arises
in the effective field theory (EFT) of gravity, where general
relativity is the leading-order theory and higher-curvature
operators encode short-distance
corrections~\cite{Donoghue:1994dn,Burgess:2003jk}.
In four-dimensional vacuum gravity, curvature-squared operators can be reduced to topological terms and terms removable by perturbative field redefinitions.
Consequently, cubic curvature interactions provide the leading nontrivial higher-curvature corrections to the Kerr geometry in a purely metric EFT~\cite{Cano:2019ore}.
Previous analytic solutions for rotating black holes in cubic gravity have largely relied on slow-rotation or large-distance expansions~\cite{Cano:2019ore, Burger:2019wkq}. Recently, Hu et al.~\cite{Hu:2026ute} derived a horizon-regular analytic metric at first order in the cubic coupling while retaining the full dependence on spin and radius.
This solution allows us to study near-horizon signatures of cubic gravity without a slow-rotation expansion.

In this work, we use this metric to extend the ballistic
magnetofluid model~\cite{Hou} to rotating black holes in parity-even cubic gravity.
We determine the dynamics, thermodynamic properties, and magnetic field structure of the accretion flow self-consistently in the modified spacetime.
We then compute $230\,\mathrm{GHz}$ images of a geometrically thick disk using thermal synchrotron emission and general relativistic radiative transfer.
Our analysis covers a range of black hole spins, viewing inclinations, and coupling parameters.
For larger positive couplings, we find a distinct dark band inside the bright ring.
We investigate its physical origin by examining how the cubic curvature correction affects the density transport,
electron temperature, and synchrotron emission of the accretion flow.

The rest of the paper is organized as follows.
Section~\ref{sec:theory} briefly introduces parity-even cubic gravity and the corresponding rotating black hole metric.
In Sec.~\ref{sec:disk}, we construct the ballistic magnetofluid model in the modified spacetime and describe the calculation of thermal synchrotron emission and radiative transfer.
Section~\ref{sec:images} presents the thick-disk images for different spins, viewing inclinations, and coupling parameters.
In Sec.~\ref{sec:dark-band}, we investigate the physical origin of the dark band and its dependence on the thermodynamic boundary conditions and the coupling parameter.
In Sec.~\ref{sec:sum}, we summarize our results and discuss directions for future work.
Throughout the paper, we adopt natural units $G=c=1$.

\section{Rotating black hole spacetime in cubic gravity}
\label{sec:theory}
General relativity could be regarded as the leading term of the gravitational effective field theory, in which higher-curvature operators encode short-distance corrections~\cite{Donoghue:1994dn,Burgess:2003jk}. In the four-dimensional vacuum case, the curvature-squared operators are topological and redundant under field redefinitions at this order, leaving cubic curvature invariants as the leading nontrivial corrections to Kerr~\cite{Cano:2019ore}. The implications of cubic gravity for gravitational-wave emission and binary black-hole waveforms have also been explored~\cite{Yang:2026erj,Yang:2026csy}. In this work, we consider the same parity-even interaction of Ref.~\cite{Hu:2026ute},
\begin{equation}
 S=\frac{1}{16\pi}\int d^4x\sqrt{-g}\,
 \left(R+\alpha_e \mathcal I_3\right),
 \label{eq:cubic_action}
\end{equation}
where $\mathcal I_3=R_{\mu\nu}{}^{\rho\sigma}R_{\rho\sigma}{}^{\alpha\beta}R_{\alpha\beta}{}^{\mu\nu}$ and $\alpha_e$ is the coupling constant with dimensions of length to the fourth power. We assume that matter and electromagnetic fields are minimally coupled to the metric appearing in Eq.~\eqref{eq:cubic_action}, and neglect the backreaction of the accretion flow on the
background spacetime.

Previous constructions of rotating black-hole solutions in higher-derivative gravity have employed high-order slow-rotation expansions~\cite{Cano:2019ore}, scattering-amplitude methods for extracting long-distance gravitational fields~\cite{Burger:2019wkq},
and numerical spectral methods supplemented by spin-dependent fits~\cite{Lam:2025fzi}.
These approaches have provided useful insights, although analytic results have generally been limited to slow-spin or large-distance approximations. Recently, Hu et al. derived a horizon-regular analytic metric at first order in the cubic coupling, retaining the full dependence on spin and radius~\cite{Hu:2026ute}. Their construction treats the cubic contribution evaluated on Kerr as a known source in the linearized Einstein equation, $\delta G_{\mu\nu}[h]=\mathcal S_{\mu\nu}[g^{\rm Kerr}]$.
Projecting the field equations onto the Kinnersley tetrad yields a stationary, sourced Teukolsky equation for $\Psi_0^{(1)}$~\cite{Teukolsky:1973ha}. The expansion in spin-weighted angular harmonics reduces the problem to radial equations solved by Green-function methods, subject to horizon regularity and the absence of external tidal fields. The metric is then reconstructed from the associated $\Psi_4^{(1)}$ and Ricci-source projections through Newman--Penrose radial transport equations in a traceful outgoing radiation gauge~\cite{Li:2026hpw,Hu:2026ute}. The nested radial integrations are encoded in an auxiliary potential $\mathcal P$, satisfying $\partial_r^4\mathcal P=\Psi_0^{(1)}$, with the remaining integration freedom fixed by asymptotic flatness and the ADM charges. Building on this framework, Li et al. obtained more compact closed-form expressions for rotating black hole metrics in higher-curvature gravity, including the parity-even cubic interaction considered here, without the need for angular-mode decomposition~\cite{Li:2026rkf}.

For the black-hole imaging analysis presented here, we adopt horizon-penetrating ingoing coordinates $x^\mu=(v,r,\theta,\phi)$. With spin parameter $a$, $\Sigma=r^2+a^2\cos^2\theta$, $\Delta=r^2-2Mr+a^2$, and $W=r^2+a^2$, the metric at fixed ADM mass $M$ and angular momentum $Ma$ takes the form
\begin{equation}
 g_{\mu\nu}=g_{\mu\nu}^{\rm Kerr}+\lambda h_{\mu\nu}
 +\mathcal O(\lambda^2),\qquad
 \lambda=\frac{\alpha_e}{M^4},
 \label{PerturbedMetric}
\end{equation}
where we denote the background Kerr metric by $\bar g_{\mu\nu}\equiv g_{\mu\nu}^{\rm Kerr}$.
The Kerr background metric reads
\begin{align}
 ds_{\rm Kerr}^2={}&-\left(1-\frac{2Mr}{\Sigma}\right)dv^2
 +2\,dv\,dr-\frac{4Mar\sin^2\theta}{\Sigma}\,dv\,d\phi
 \nonumber\\
 &-2a\sin^2\theta\,dr\,d\phi+\Sigma\,d\theta^2
 \nonumber\\
 &+\sin^2\theta\left(W+\frac{2Ma^2r\sin^2\theta}{\Sigma}\right)d\phi^2.
 \label{eq:cubic_kerr}
\end{align}
The traceful outgoing radiation gauge adopted in Ref.~\cite{Hu:2026ute} implies $h_{r\mu}=0$ in the ingoing coordinates, so the metric perturbation takes the form
\begin{equation}
 h_{\mu\nu}=\begin{pmatrix}
 h_{vv}&0&h_{v\theta}&h_{v\phi}\\
 0&0&0&0\\
 h_{v\theta}&0&h_{\theta\theta}&h_{\theta\phi}\\
 h_{v\phi}&0&h_{\theta\phi}&h_{\phi\phi}
 \end{pmatrix}.
\end{equation}
We adopt the explicit components of Eqs.~(S73)--(S74) in Ref.~\cite{Hu:2026ute}. The spin and coupling parameters are subject to the
modified extremality bound $a/M<1-\lambda/7$, valid to first order in $\lambda$~\cite{Li:2026rkf}.

The metric correction also shifts the location of the outer horizon. To first order in $\lambda$, the horizon is a null hypersurface located at
\begin{equation}
 r_H(\theta)=r_++\lambda f_H(\theta)+\mathcal O(\lambda^2),
 \qquad r_+=M+\sqrt{M^2-a^2},
\end{equation}
where, in units $M=1$,
\begin{equation}
 f_H=\frac{\Sigma_+U_+}{8\sqrt{1-a^2}},
 \qquad U\equiv\frac{\Delta^2}{\Sigma^2}h_{ll},
\end{equation}
as derived in Eq.~(S75) of Ref.~\cite{Hu:2026ute}. Here a subscript $+$ denotes evaluation at the Kerr outer horizon $r=r_+$, and $h_{ll}\equiv h_{\mu\nu}l^\mu l^\nu$ is the projection of $h_{\mu\nu}$ onto the outgoing Kinnersley principal null vector $l^\mu$. The solution is regular at the future horizon, asymptotically flat at spatial infinity, and reduces to Kerr as $\lambda\to0$.

The cubic coupling has been constrained by both X-ray quasi-periodic oscillations (QPOs)~\cite{Allahyari:2025bvf} and gravitational-wave (GW) observations~\cite{Zhu:2026dyu}.
Considering the QPO data from GRO J1655$-$40~\cite{Beer:2001cg}, with a black hole mass of $M_{\rm BH}=5.4\pm0.3~M_\odot$, Allahyari et al. obtained the $2\sigma$ upper bounds $|\alpha_e|^{1/4}<8.77~\mathrm{km}$ for $\alpha_e<0$ and $\alpha_e^{1/4}<5.46~\mathrm{km}$ for $\alpha_e>0$~\cite{Allahyari:2025bvf}.
More recently, an analysis of GW230627\_015337, with component masses $m_1\simeq8.4~M_\odot$ and $m_2\simeq5.74~M_\odot$, yielded $|\alpha_e|^{1/4}<17.1~\mathrm{km}$ at 90\% credibility~\cite{Zhu:2026dyu, LIGOScientific:2025slb}.
In what follows, we set $M=1$ for convenience and consider $0\leq\lambda\leq0.1$, corresponding to $0\leq\alpha_e\leq0.1$ in units of $M^4$. For a universal coupling $\alpha_e$, the dimensionless coupling scales as $\lambda=\alpha_e/M^4$. We adopt this range for a theoretical exploration of how cubic curvature corrections modify the accretion flow and resulting images.

\section{Thick accretion disk in cubic gravity}
\label{sec:disk}

Building on the near-horizon ballistic magnetofluid
model~\cite{Hou},
we adopt the conical Kerr solution as the background flow and impose boundary conditions at the horizon.
In this background solution, the fluid falls into the black hole at a constant polar angle.
In parity-even cubic gravity, 
the polar angle changes if the polar component of the four-velocity acquires a nonzero first-order correction.
To determine how the perturbed flow affects the radiation,
we derive the first-order correction to the four-velocity and then calculate the number density, electron temperature, and comoving magnetic field.

\subsection{Ballistic approximation and fluid four-velocity}

We treat the accretion flow as an ideal, adiabatic magnetofluid composed of electrons and protons,
neglecting the effects of viscosity and radiative cooling on the fluid motion.
In this near-horizon model,
both the sound speed and the Alfv\'en speed are much smaller than the speed of light.
For a smooth, rapidly infalling flow, the effects of pressure gradients and magnetic stresses on the trajectories can be neglected at leading order,
so the fluid approximately follows timelike geodesics.
This is the ballistic approximation.
We assume that the near-horizon accretion flow remains in this regime in the presence of cubic curvature corrections
and thus determine the fluid four-velocity $u^\mu$ from timelike geodesics of the perturbed metric $g_{\mu\nu}$.

We first consider the background Kerr solution.
Throughout this section, a subscript $0$ denotes a Kerr background
quantity, and four-velocity components are given in ingoing coordinates
$(v,r,\theta,\phi)$.
We adopt the conical accretion flow falling from rest at infinity,
with specific energy $E=1$, specific angular momentum $L=0$, and Carter
constant $Q=0$~\cite{Zhang}.
The ingoing branch has $u_0^\theta=0$ and $u_0^r=-K/\Sigma$,
where $K(r)=\sqrt{2rW}$ in units $M=1$.
The covariant four-velocity takes the horizon-regular form
\begin{equation}
u_{0\mu}=(-1,P_0,0,0),
\qquad
P_0(r)=\frac{W}{W+K}.
\label{eq:background}
\end{equation}

We now determine the first-order correction to this flow in
parity-even cubic gravity, keeping $E=1$ and $L=0$.
For a locally irrotational geodesic flow, the covariant four-velocity
is given by $u_\mu=\partial_\mu S$, where $S$ is Hamilton's principal
function per unit mass.
With these conserved quantities, $S$ takes the form
$S=-v+S_0(r)+\lambda S_1(r,\theta)+\ord(\lambda^2)$,
where $S_0'(r)=P_0(r)$.
Since $u_0^\theta=0$, the Hamilton--Jacobi equation at first order
in $\lambda$ reduces to
\begin{equation}
2u_0^r\,\partial_r S_1=h_{\mu\nu}u_0^\mu u_0^\nu.
\label{eq:hjlinear}
\end{equation}

With $u_\mu=u_{0\mu}+\lambda u_{1\mu}+\ord(\lambda^2)$,
the first-order correction is $u_{1\mu}=\partial_\mu S_1$.
We impose $u_{1\theta}\to0$ at infinity so that the flow has the same
initial polar momentum as the background solution.
Equation~\eqref{eq:hjlinear} and the integrability condition
$\partial_r u_{1\theta}=\partial_\theta u_{1r}$ then give
\begin{align}
u_{1r}(r,\theta)
&=\frac{h_{\mu\nu}u_0^\mu u_0^\nu}{2u_0^r},
\nonumber\\
u_{1\theta}(r,\theta)
&=-\int_r^\infty
\partial_\theta u_{1r}(s,\theta)\,\dd s.
\label{eq:momenta}
\end{align}
The integral is taken at fixed $\theta$.
Thus, an angular variation in the radial momentum correction
can generate polar momentum even when the polar momentum vanishes at infinity.

Expanding the contravariant four-velocity as
$u^\mu=u_0^\mu+\lambda u_1^\mu+\ord(\lambda^2)$
and defining $H_\mu=h_{\mu\nu}u_0^\nu$, we obtain
\begin{equation}
u_1^\mu
=g_{\rm Kerr}^{\mu r}u_{1r}
+g_{\rm Kerr}^{\mu\theta}u_{1\theta}
-g_{\rm Kerr}^{\mu\nu}H_\nu.
\label{eq:ufinal}
\end{equation}
In ingoing coordinates, the metric perturbation satisfies
$h_{r\mu}=0$. The four components of the velocity correction
therefore reduce to
\begin{align}
\Sigma u_1^v
&=Wu_{1r}-a^2\sin^2\theta\,H_v-aH_\phi,
\nonumber\\
\Sigma u_1^r
&=\Delta u_{1r}-WH_v-aH_\phi,
\nonumber\\
\Sigma u_1^\theta
&=u_{1\theta}-H_\theta,
\nonumber\\
\Sigma u_1^\phi
&=au_{1r}-aH_v-\frac{H_\phi}{\sin^2\theta}.
\label{eq:components}
\end{align}
Since $u_0^\theta=0$, the streamlines depart from the background
cones wherever $u_{1\theta}-H_\theta\ne0$.
This polar deflection can modify the density and magnetic field
distributions outside the horizon even when the horizon boundary
conditions are held fixed.

\subsection{Number density and adiabatic temperature}

Once we have obtained the fluid four-velocity,
we use particle number conservation to determine the number density throughout the flow.
We take the density profile on the horizon as the boundary condition.
Let $n$ be the electron number density in the fluid rest frame.
For a fully ionized, electrically neutral hydrogen plasma, the proton number density is also $n$.
With $D=\sqrt{-\det g_{\mu\nu}}$,
we obtain the particle number conservation equation for a stationary, axisymmetric flow,
\begin{equation}
\nabla_\mu(nu^\mu)
=\frac1D\left[
\partial_r(Dnu^r)+\partial_\theta(Dnu^\theta)
\right]=0.
\label{eq:conservation}
\end{equation}
To determine the density outside the horizon from its value on the horizon,
we must first identify where each streamline intersects the horizon.

The fluid at $(r,\theta)$ falls inward along a unique streamline.
Let $\theta_H$ denote the polar angle at which this streamline crosses the horizon.
In the background Kerr conical flow, the polar angle is constant along each
streamline, so $\theta_H=\theta$. If the metric perturbation induces polar
motion, $\theta_H$ can differ from the local polar angle $\theta$.
To identify the horizon boundary value associated with $(r,\theta)$, we label
the streamline by its polar angle at the horizon, defining
$\ell(r,\theta)\equiv\theta_H$. All points on the same streamline share the
same horizon crossing, so $\ell$ is constant along the streamline.
It therefore obeys $u^\mu\partial_\mu\ell=0$, which in a stationary, axisymmetric flow reduces to
\begin{equation}
u^r\partial_r\ell+u^\theta\partial_\theta\ell=0.
\end{equation}
In the Kerr background, the streamline label reduces to $\ell_0(r,\theta)=\theta$.
We therefore expand the label in the coupling parameter $\lambda$ as
\begin{equation}
\ell(r,\theta)
=\theta+\lambda\chi(r,\theta)+\ord(\lambda^2),
\end{equation}
where $\chi$ gives the first-order correction relating the local polar angle $\theta$ to the horizon-crossing angle $\theta_H$.

Substituting $r_H(\theta)=r_++\lambda f_H(\theta)+\ord(\lambda^2)$ into the horizon boundary condition $\ell(r_H(\theta),\theta)=\theta$
and expanding at fixed $\theta$ gives $\chi(r_+,\theta)+f_H(\theta)\,\partial_r\ell_0(r_+,\theta)=0$.
The background label $\ell_0(r,\theta)=\theta$ is independent of $r$, so $\chi(r_+,\theta)=0$.
With this boundary condition,
radial integration of the first-order transport equation $u_0^r\partial_r\chi=-u_1^\theta$ at fixed $\theta$ gives
\begin{equation}
\chi(r,\theta)
=-\int_{r_+}^{r}
\frac{u_1^\theta(s,\theta)}{u_0^r(s,\theta)}\,\dd s.
\label{eq:chi}
\end{equation}

Since the fluid follows curves of constant $\ell$ in the $(r,\theta)$ plane,
the radial and polar particle fluxes are proportional to $-\partial_\theta\ell$ and $\partial_r\ell$, respectively.
Equation~\eqref{eq:conservation} implies that the common factor of proportionality is constant along each streamline, giving
\begin{equation}
Dnu^r=-\mathcal F(\ell)\partial_\theta\ell,
\qquad
Dnu^\theta=\mathcal F(\ell)\partial_r\ell.
\label{eq:fluxpair}
\end{equation}
Here $\mathcal F(\ell)\dd\ell$ is the number of particles passing through the stream tube
between neighboring streamlines per unit coordinate time and per unit azimuthal angle.
We take the inward flux to be positive.

Let $n_h(\ell)$ be the number density where the streamline crosses the outer horizon.
The boundary condition $\ell(r_H(\theta_H),\theta_H)=\theta_H$ gives $(\partial_\theta\ell+r'_H\partial_r\ell)_H=1$,
where $r'_H=\dd r_H/\dd\theta_H$.
Using this relation to eliminate $\mathcal F(\ell)$, we obtain the number density at any point,
\begin{equation}
n(r,\theta)=n_h(\ell)\,N(r,\theta),
\quad
N=
\frac{[-D(u^r-r'_H u^\theta)]_{H,\ell}}
{D(-u^r)}\,\partial_\theta\ell.
\label{eq:density}
\end{equation}
Here $[\,\cdot\,]_{H,\ell}$ denotes evaluation at $(r_H(\ell),\ell)$. The factor $N$ describes density transport along a streamline.

Using the relation $D_0(-u_0^r)=K\sin\theta$ in the Kerr background
and defining $\eta=\frac12\Kerr^{\mu\nu}h_{\mu\nu}+u_1^r/u_0^r$, we expand $D(-u^r)$ to first order to obtain
\begin{equation}
D(-u^r)=K\sin\theta(1+\lambda\eta)
+\ord(\lambda^2).
\end{equation}
Since $r'_H=\ord(\lambda)$ and $u^\theta=\ord(\lambda)$,
the term $r'_H u^\theta$ in Eq.~\eqref{eq:density} first contributes at second order.
Expanding the density transport factor to first order gives
\begin{align}
N&=\frac{K_+}{K}
\left(1+\lambda\mathcal N_1\right)
+\ord(\lambda^2),\nonumber\\
\mathcal N_1
&=\eta_+-\eta
+f_H\left(\frac{K'}{K}\right)_+
+\partial_\theta\chi+\chi\cot\theta.
\label{eq:N1}
\end{align}
Here $K_+=K(r_+)$, $\eta_+=\eta(r_+,\theta)$, and $K'=\dd K/\dd r$.
The density transport correction thus receives contributions from the radial flux correction, the horizon shift, and the polar deflection. Let $N_0(r)\equiv K_+/K(r)$ denote the Kerr transport factor. In our numerical calculations, we adopt the exponential form $N=N_0\exp(\lambda\mathcal N_1)$. This form agrees with Eq.~\eqref{eq:N1} to first order in $\lambda$ and ensures that both the density and electron temperature remain positive.

To specify the horizon density, we adopt a Gaussian profile in $\sin\ell$ that peaks at the equator~\cite{Zhang},
\begin{equation}
n_h(\ell)
=n_i\exp\!\left[
-\frac{(\sin\ell-1)^2}{\sigma^2}
\right]\,.
\label{eq:boundary}
\end{equation}
Here $n_i$ is the number density at the equator on the horizon, and $\sigma$ controls the angular width of the disk.

To determine the electron temperature,
we take the electrons to be ultrarelativistic and the protons to be nonrelativistic,
with a constant ion-to-electron temperature ratio $z=T_{\rm ion}/T_e$~\cite{Hou}.
Since both species have number density $n$,
the total pressure is $p=(1+z)nk_BT_e$.
The mean thermal energies of an electron and a proton are $3k_BT_e$ and $3k_BT_{\rm ion}/2$, respectively,
giving a thermal internal energy density $e_{\rm int}=(3+3z/2)nk_BT_e$.
Substituting these expressions into the first law along a streamline, $\dd(e_{\rm int}/n)=-p\,\dd(1/n)$,
and using the constancy of $z$, we find $\dd\ln T_e=\gamma_T\,\dd\ln n$, where $\gamma_T=2(1+z)/[3(2+z)]$.
We assume a uniform electron temperature on the horizon, $T_{e,h}(\ell)=T_i$.
With this boundary condition, we integrate along the streamline labeled by $\ell$ from the horizon to $(r,\theta)$ and obtain
\begin{equation}
T_e(r,\theta)
=T_i\left[\frac{n(r,\theta)}{n_h(\ell)}\right]^{\gamma_T}
=T_i N(r,\theta)^{\gamma_T}.
\label{eq:dn}
\end{equation}

For the thick accretion disk, we take $z=20$~\cite{Zhang}, which gives $\gamma_T=7/11$.
Substituting the first-order expansion of the density transport factor into the preceding expression gives the electron temperature
\begin{equation}
T_e
=T_i\left(\frac{K_+}{K}\right)^{7/11}
\left(1+\frac{7}{11}\lambda\mathcal N_1\right)
+\ord(\lambda^2).
\label{eq:temperature}
\end{equation}
In the Kerr limit $\lambda=0$, we have $\ell=\theta$, and the number density and electron temperature reduce to
\begin{equation}
n=n_h(\theta)
\sqrt{\frac{R_0(r_+)}{R_0(r)}},
\qquad
T_e=T_i
\left[
\frac{R_0(r_+)}{R_0(r)}
\right]^{7/22},
\end{equation}
where $R_0(r) \equiv K(r)^2 $, in agreement with the results for conical accretion flows in Kerr spacetime~\cite{Hou,Zhang}.

\subsection{Magnetic field and thermal synchrotron radiation}

The thermal synchrotron emissivity depends on the magnetic field strength
and on the angle between the magnetic field and the direction of photon propagation in the comoving frame.
We therefore first determine the magnetic field in the accretion flow.
In ideal MHD, the electric field vanishes in the comoving frame, so
$F_{\mu\nu}u^\nu=0$~\cite{Gammie:2003rj}.
We consider a magnetic field configuration with
vanishing field-line angular velocity
$\Omega_F=0$~\cite{McKinney:2006dx},
for which $F_{v\mu}=0$.

Let $A_\phi(r,\theta)$ denote the azimuthal component of the electromagnetic
four-potential. Since $F_{\mu\nu}=\partial_\mu A_\nu-\partial_\nu A_\mu$,
the azimuthal component of the ideal MHD condition, $F_{\phi\nu}u^\nu=0$,
reduces to
\begin{equation}
u^r\partial_r A_\phi+u^\theta\partial_\theta A_\phi=0.
\end{equation}
Thus, $A_\phi$ is constant along each streamline, and we can write the
magnetic flux function as $A_\phi=\Psi(\ell)$, where $\ell$ labels the
streamline. On the horizon, we adopt a split monopole distribution of
magnetic flux~\cite{Blandford:1977ds, Komissarov:2004ms},
\begin{equation}
\Psi'(\ell)=\frac{\dd\Psi}{\dd\ell}
=\Psi_0\,\mathrm{sgn}(\cos\ell)\sin\ell,
\end{equation}
where $\Psi_0$ sets the magnetic field strength and the sign function
accounts for the reversal of magnetic polarity across the equator.

Combining $F_{\mu\nu}=\partial_\mu A_\nu-\partial_\nu A_\mu$
with the ideal MHD condition gives
\begin{equation}
F_{\theta\phi}=\Psi'(\ell)\partial_\theta\ell,\quad
F_{r\phi}=-\frac{u^\theta}{u^r}F_{\theta\phi},\quad
F_{r\theta}=\frac{u^\phi}{u^r}F_{\theta\phi}.
\label{eq:field}
\end{equation}
For the background conical flow considered here, $u_0^\theta=0$ and hence $F_{r\phi}=0$. Polar deflection in the perturbed spacetime generally produces a nonzero $F_{r\phi}$, altering the magnetic field orientation relative to photon propagation and thus the synchrotron emission.

The comoving magnetic field is defined by $B^\mu=-{}^*F^{\mu\nu}u_\nu$.
Using Eq.~\eqref{eq:field}, we obtain
\begin{equation}
B^\mu=\frac{F_{\theta\phi}}{Du^r}(\delta^\mu_v-u^\mu).
\end{equation}
It satisfies
\begin{equation}
B^\mu u_\mu=0,\quad
B^\mu B_\mu=\left(\frac{F_{\theta\phi}}{Du^r}\right)^2(1+g_{vv}).
\end{equation}
The metric perturbation affects the magnetic field components through the
fluid four-velocity, and the field strength also depends explicitly on $D$ and $g_{vv}$.
When $\lambda=0$, we have $F_{\theta\phi}=\Psi_0\,\mathrm{sgn}(\cos\theta)\sin\theta$,
recovering the split monopole magnetic field model in the Kerr background.
For each spacetime, we fix $|\Psi_0|$ by specifying the equatorial magnetic field strength $B_i$ on the outer horizon.

The synchrotron emissivity depends on the component $B_\perp$ of the comoving magnetic field perpendicular to the photon propagation direction.
It satisfies $B_\perp^2=B^\mu B_\mu-(B^\mu k_\mu)^2/\nu^2$,
where $k^\mu$ is the photon four-momentum and $\nu=-k_\mu u^\mu$ is the photon frequency measured in the comoving frame.
For an isotropic distribution of ultrarelativistic thermal electrons
in the comoving frame, we adopt the angle-dependent synchrotron
emissivity~\cite{Leung_2011}
\begin{equation}
j_\nu
=\frac{\pi e^2n\nu}{3\sqrt{2}\,\Theta_e^2}
\left(1+2^{11/12}X^{-1/3}\right)^2
e^{-X^{1/3}},
\label{eq:emissivity}
\end{equation}
where $X=9\pi m_e\nu/(e\Theta_e^2B_\perp)$ is the dimensionless
frequency and $\Theta_e=k_BT_e/m_e$ is the dimensionless electron
temperature. Here $m_e$ and $e$ denote the electron mass and the
magnitude of its charge, respectively.
The thermal absorption coefficient follows from Kirchhoff's law,
$\alpha_\nu=j_\nu/B_\nu(T_e)$, where $B_\nu(T_e)$ is the Planck
function.

Let $\nu_o$ denote the frequency measured by the observer. Neglecting scattering, the covariant radiative transfer equation
gives the observed specific intensity~\cite{Lindquist:1966igj,Younsi:2012ha}
\begin{equation}
I_{\nu_o}
=\nu_o\int_{\xi_s}^{\xi_o}
g_{\rm red}^2\,j_\nu\,
e^{-\tau(\xi,\xi_o)}\,\dd\xi,
\label{eq:intensity}
\end{equation}
where $g_{\rm red}=\nu_o/\nu$ is the redshift factor and
$\tau(\xi,\xi_o)=\int_\xi^{\xi_o}\nu\alpha_\nu\,\dd\xi'$
is the optical depth from the emission point to the observer.
Here $\xi$ is an affine parameter, and the subscripts $s$ and $o$
denote the starting point of the ray and the observer, respectively.

We compute the disk images by ray-tracing.
For each pixel on the observer's screen,
we numerically trace a null geodesic through the perturbed spacetime
to the emitting region and integrate the radiative transfer equation
along that ray.

\section{The images of the thick accretion disk}
\label{sec:images}

The metric perturbation changes the fluid four-velocity, the electron number
density, and the magnetic field.
We use the accretion flow derived in the previous section to model the thermal synchrotron emission from the disk.
We then compare the resulting images with those for a Kerr black hole.

\subsection{Magnetic field strength and electron number density}
\label{sec:parameters}

We first specify the model parameters.
On the horizon, we set the electron temperature to $T_i=10^{11}\,\mathrm{K}$
and the equatorial electron number density to $n_i=10^{12}\,\mathrm{m}^{-3}$.
These values are representative of the plasma surrounding M87*~\cite{Vincent:2022fwj}.
We set the characteristic magnetic field strength to $B_i=10\,\mathrm{G}$,
consistent with the estimated order of magnitude of the field near M87* \cite{EventHorizonTelescope:2021srq}.
For comparison with the thick disk model of Zhang et al.~\cite{Zhang},
we adopt the disk thickness parameter $\sigma=0.2$ and the ion-to-electron temperature ratio $z=20$.
All images are computed at an observed frequency of $\nu_o=230\,\mathrm{GHz}$.
\begin{figure*}[t]
    \centering
    \includegraphics[width=\textwidth]{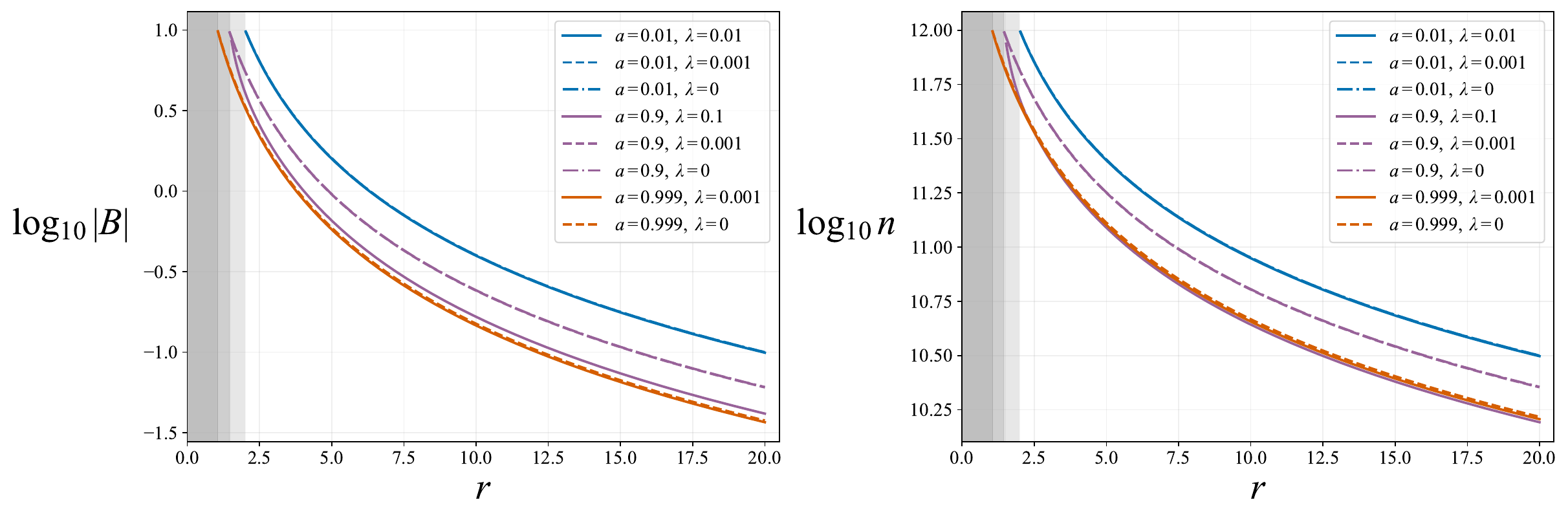}
    \caption{Radial profiles of the magnetic field strength
    $|B|=\sqrt{B^\mu B_\mu}$ (left) and electron number density $n$ (right)
    in the equatorial plane ($\theta=\pi/2$). The radius is in units of $M$.
    The vertical axes show the logarithms of the field strength in gauss
    and the number density in $\mathrm{m}^{-3}$, respectively.
    The legend gives the spin $a$ and coupling $\lambda$ for each curve.
    Gray shading indicates the regions inside the horizons for the chosen parameter
    values.}
    \label{fig:fluid-profiles}
\end{figure*}

Figure~\ref{fig:fluid-profiles} shows how the metric perturbation affects the
accretion-flow profiles in the equatorial plane ($\theta=\pi/2$).
Both the magnetic field strength
and the electron number density decrease with increasing radius for all parameter values shown.
In the Kerr background,
increasing the spin gives a weaker magnetic field and a lower electron number density at the same radius.
For $\lambda=0.001$, both profiles remain close to their Kerr counterparts,
although a small difference in both profiles is visible at $a=0.999$.

At the low spin $a=0.01$, the profiles remain close to the Kerr results even for $\lambda=0.01$.
A larger departure is apparent for $a=0.9$ and $\lambda=0.1$.
At $r=10M$, the magnetic field is about $32\%$ weaker
and the electron number density about $31\%$ lower than in Kerr spacetime at the same spin.

\subsection{Disk images and intensity cuts}
\label{sec:disk-images-cuts}

\begin{figure*}[t]
    \centering
    \includegraphics[width=\textwidth]{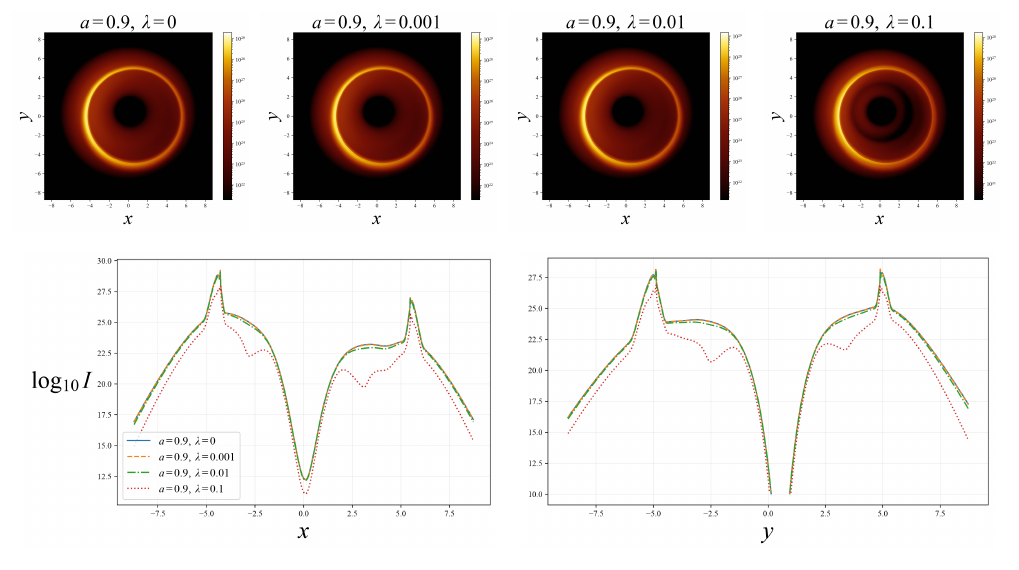}
    \caption{Thick disk images and intensity cuts for $a=0.9$ and
    $\theta_o=17^\circ$. The upper panels show, from left to right,
    $\lambda=0$, $0.001$, $0.01$, and $0.1$, with $\lambda=0$
    corresponding to Kerr spacetime. Each image has a logarithmic color
    scale whose range is set by its peak intensity. The lower panels show
    the horizontal (left) and vertical (right) intensity cuts.}
    \label{fig:a09-images}
\end{figure*}

Figure~\ref{fig:a09-images} shows how the images change with the coupling
$\lambda$ at fixed spin $a=0.9$ and viewing inclination $\theta_o=17^\circ$.
In the upper panels of Fig.~\ref{fig:a09-images},
all four images show a bright ring surrounding a central dark region.
The lower panels show the horizontal and vertical intensity cuts.
At $\lambda=0.001$, both cuts nearly coincide with the Kerr results.
At $\lambda=0.01$, the intensity remains similar to that of
Kerr, but it is slightly lower inside the bright ring.
At $\lambda=0.1$, the peaks in both cuts remain close to their Kerr positions,
but their intensities decrease by about an order of magnitude.
The most pronounced change in morphology occurs inside the bright ring,
where a dark band appears between the ring and the central dark region.
The band is clearest on the right side of the image.
We examine its origin in Sec.~\ref{sec:dark-band}.

\begin{figure*}[t]
    \centering
    \includegraphics[width=\textwidth]{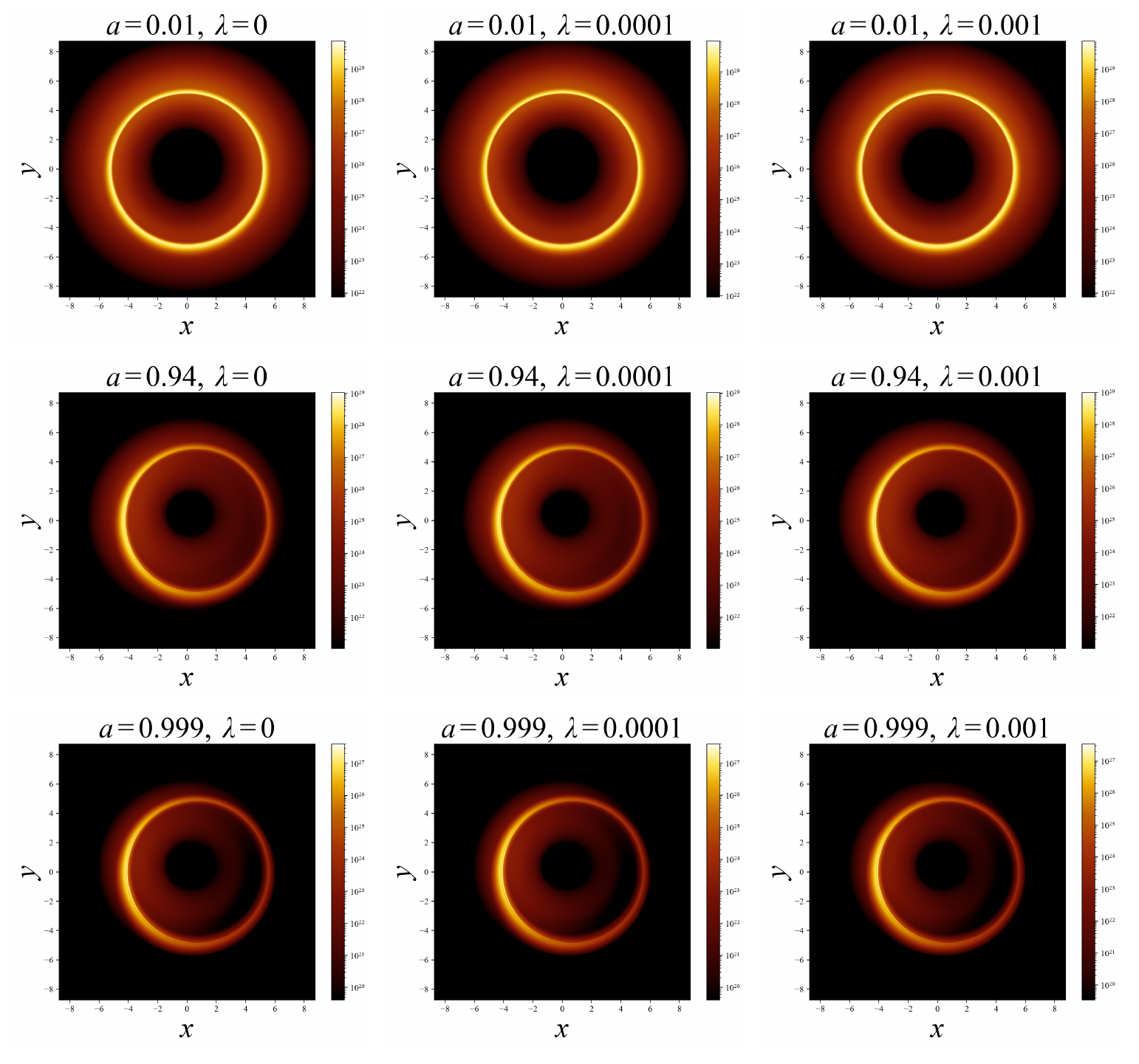}
    \caption{Specific intensity at $230\,\mathrm{GHz}$ for a thick disk
    viewed at $\theta_o=17^\circ$. From top to bottom, the rows correspond
    to $a=0.01$, $0.94$, and $0.999$. From left to right, the columns
    correspond to Kerr spacetime ($\lambda=0$), $\lambda=10^{-4}$, and
    $\lambda=10^{-3}$.
    The coordinates $x$ and $y$ denote the horizontal and vertical positions
    on the observer's screen, respectively.
    }
    \label{fig:spin-small-coupling}
\end{figure*}

Figure~\ref{fig:spin-small-coupling} compares the images at
$\theta_o=17^\circ$ for different spins and small couplings
$\lambda=10^{-4}$ and $10^{-3}$, with the Kerr images as a reference.
At $a=0.01$, a narrow, nearly circular bright ring surrounds the central dark region.
Light rays that pass close to the black hole can bend around it before reaching the observer.
These strongly lensed rays contribute to the bright ring near the critical curve on the observer's screen~\cite{Gralla:2019xty, Chael:2021rjo}.
The left and right sides of the ring are comparable in brightness, with a broader, fainter region visible outside the ring.
At $a=0.94$ and $0.999$, the visible emission outside the ring occupies a narrower region,
and the left side of the ring is distinctly brighter than the right.
This asymmetry is consistent with Doppler boosting on the approaching side of the flow~\cite{EventHorizonTelescope:2019pgp}.
At $a=0.999$, a dark arc is also visible along the right inner edge of the ring.
Such a feature is expected when rays propagate nearly parallel to the magnetic field in the main emitting region,
reducing the thermal synchrotron emissivity along the line of sight~\cite{EventHorizonTelescope:2021btj,Gelles:2021kti}. The arc is already visible in the Kerr image at the same spin.

\begin{figure*}[t]
    \centering
    \includegraphics[width=\textwidth]{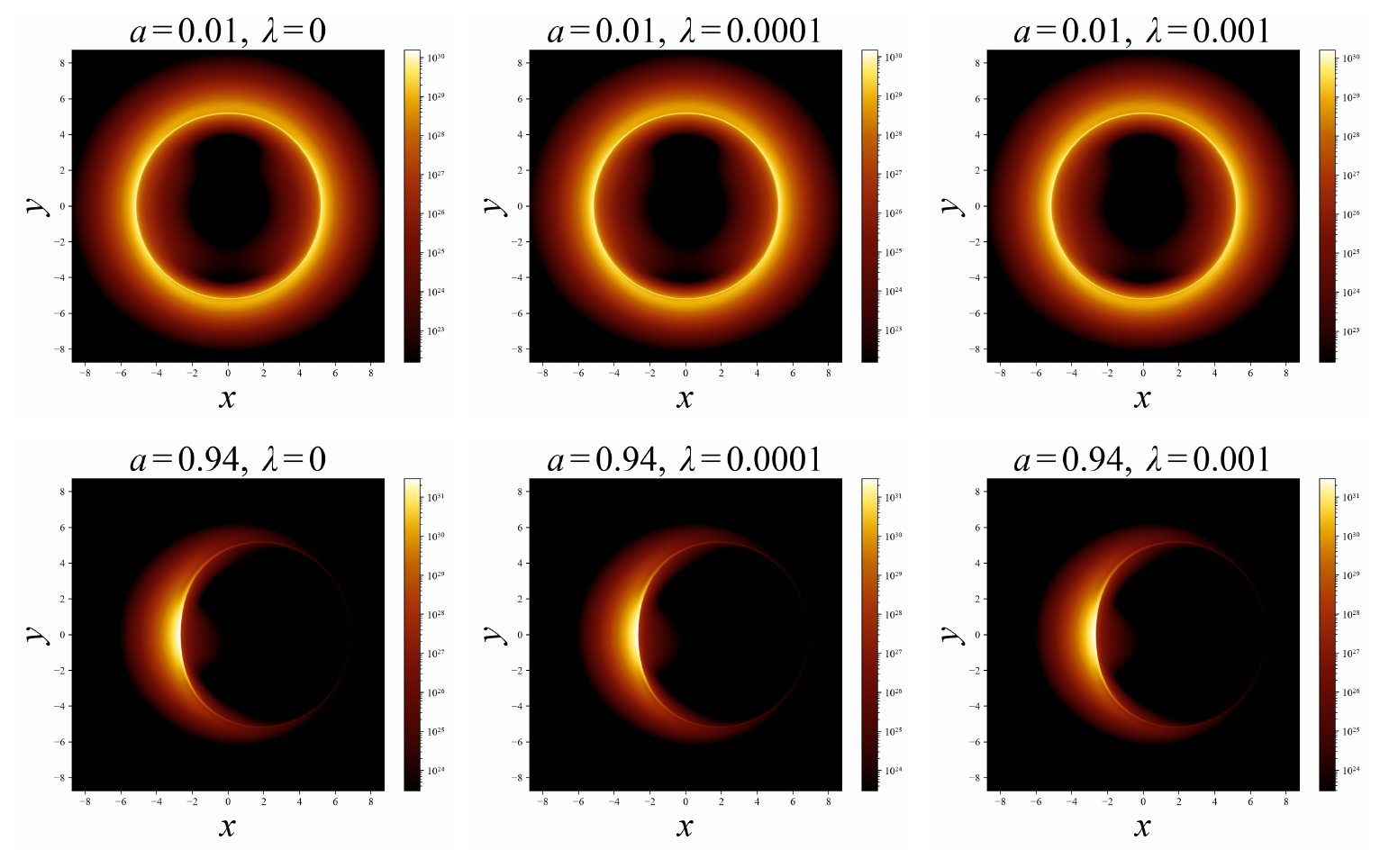}
    \caption{Specific intensity at $230\,\mathrm{GHz}$ for a thick disk
    viewed at $\theta_o=80^\circ$. The upper and lower rows correspond to
    $a=0.01$ and $0.94$, respectively. From left to right, the columns
    correspond to Kerr spacetime ($\lambda=0$), $\lambda=10^{-4}$, and
    $\lambda=10^{-3}$.}
    \label{fig:t80_spin-small-coupling}
\end{figure*}

Figure~\ref{fig:t80_spin-small-coupling} shows the images at the higher inclination $\theta_o=80^\circ$.
At $a=0.01$, the left and right sides of the bright ring remain comparable in brightness,
but the dark region inside the ring is more elongated in the vertical direction than at $\theta_o=17^\circ$.
At $a=0.94$, the intensity distribution changes more markedly with inclination.
The right edge of the ring is still visible at $17^\circ$ but becomes very faint at $80^\circ$.
At this higher inclination, the bright part of the ring forms a crescent on the left.

At both inclinations, the images for $\lambda=10^{-4}$ and $10^{-3}$ closely resemble the Kerr image at the same spin.
The bright ring and the brightest region remain in nearly the same positions.
The shape of the central dark region also changes little.
Over this range of coupling, changes in spin and viewing inclination have a larger effect on the image morphology.

\begin{figure*}[t]
    \centering
    \includegraphics[width=\textwidth]{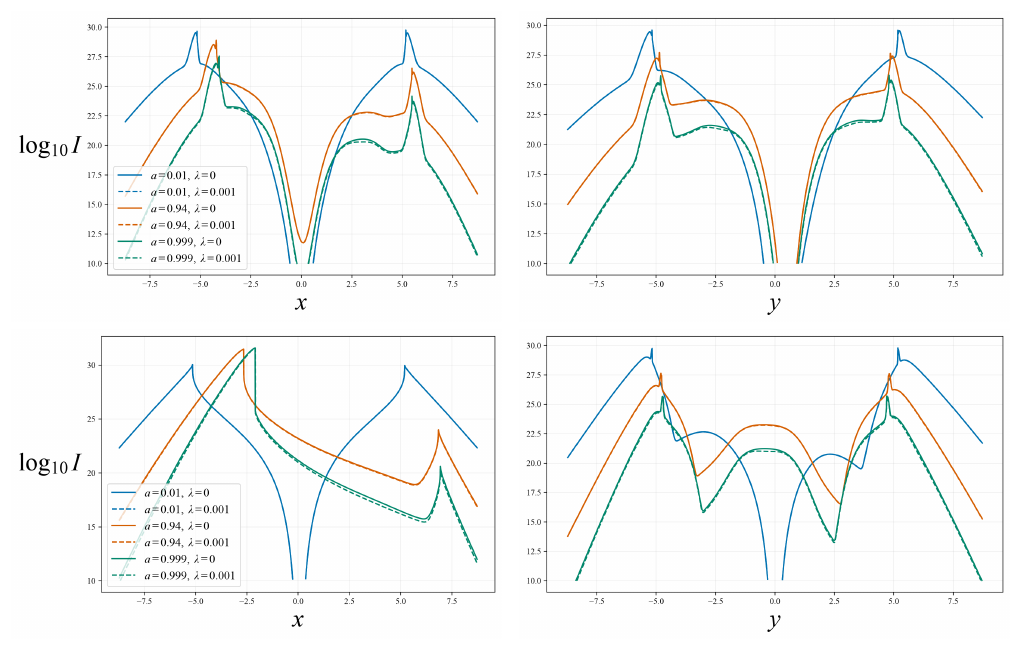}
    \caption{Specific intensity cuts at $230\,\mathrm{GHz}$. The upper and
    lower rows correspond to $\theta_o=17^\circ$ and $80^\circ$,
    respectively. The left column shows horizontal cuts ($y=0$), and the
    right column shows vertical cuts ($x=0$). Screen coordinates are in
    units of $M$, and the vertical axis shows $\log_{10} I$. Colors
    distinguish different spins. Solid and dashed curves of the same color
    correspond to Kerr spacetime ($\lambda=0$) and $\lambda=10^{-3}$,
    respectively.}
    \label{fig:intensity}
\end{figure*}

Figure~\ref{fig:intensity} shows the horizontal and vertical intensity cuts through the screen center.
Each cut crosses the bright ring twice, producing a pair of peaks.
Their sharp tips are consistent with the contribution of strongly lensed higher-order images near the critical curve~\cite{Vincent:2022fwj, Johnson:2019ljv}.

At $\theta_o=17^\circ$, both cuts show a pronounced central depression.
For $a=0.01$, the peaks have nearly equal heights and lie about $5.2M$ from the screen center on either side.
As the spin increases, the left peak of the horizontal cut moves toward the center,
while the right peak moves slightly outward.
The left peak also becomes progressively brighter than the right.
The two peaks of the vertical cut remain similar in height.
At $a=0.999$, a local minimum appears just inside the right peak of the horizontal cut,
corresponding to the dark arc along the inner edge of the ring in Fig.~\ref{fig:spin-small-coupling}.

At $\theta_o=80^\circ$, the left--right asymmetry is more pronounced at high spin.
For $a=0.94$, the horizontal peaks lie at $x\simeq-2.7$ and $6.8$,
and the left peak is about seven to eight orders of magnitude brighter than the right.
At $a=0.999$, the left peak moves to $x\simeq-2.1$, while the right peak remains near $x\simeq7$.
Their intensities differ by about eleven orders of magnitude.
The peak shifts are consistent with the spin dependence of the position of the critical curve on the screen~\cite{Gralla:2019drh,Hioki:2009na}.
At higher inclination, the flow's azimuthal motion has a larger component along the line of sight.
Doppler boosting brightens the approaching left side of the ring.

In the vertical cuts at $\theta_o=80^\circ$, the two ring peaks remain comparable in height.
The effect of spin is most apparent between them.
For $a=0.01$, the intensity reaches its minimum near the screen center.
For $a=0.94$ and $0.999$, the vertical intensity profile shows a broad central peak between two local minima.
The central emission may come in part from the foreground disk.
At this inclination, the line of sight is close to the equatorial plane,
and dense disk material between the black hole and the observer projects onto the center of the image.
Its synchrotron emission can partially fill the central dark region~\cite{Chael:2021rjo}.
A similar pattern appears in the high-inclination Kerr disk images of Ref.~\cite{Zhang}.

At fixed spin, the intensity cuts for $\lambda=10^{-3}$ closely follow the Kerr profiles.
A small difference is visible at $\theta_o=80^\circ$ and $a=0.999$,
where the intensity is slightly lower than in the Kerr case over parts of both the horizontal and vertical cuts.
The small coupling therefore affects mainly the local intensity for the cases shown.


\section{Origin and properties of the dark band}
\label{sec:dark-band}

We now examine the origin of the dark band inside the bright ring
in the $230\,\mathrm{GHz}$ image at $a=0.9$, $\lambda=0.1$,
and $\theta_o=17^\circ$.
Throughout this section, we refer to the model with the horizon
density distribution in Eq.~\eqref{eq:boundary} and a uniform
horizon electron temperature $T_i$ as the fiducial model.
As shown in the left panel of Fig.~\ref{fig:dark_band},
the dark band is most distinct on the right side of the image.
We therefore examine the intensity along the white horizontal
segment at $y=0$.
The intensity reaches a local minimum at $x_{\rm v}\simeq3.10$.
We take $x_-=2.50$ and $x_+=3.50$ as reference positions
on the inner and outer sides of the band, respectively.

\subsection{Temperature dependence of the emission}
\label{sec:band-temperature}

\begin{figure*}[t]
    \centering
    \includegraphics[width=\textwidth]{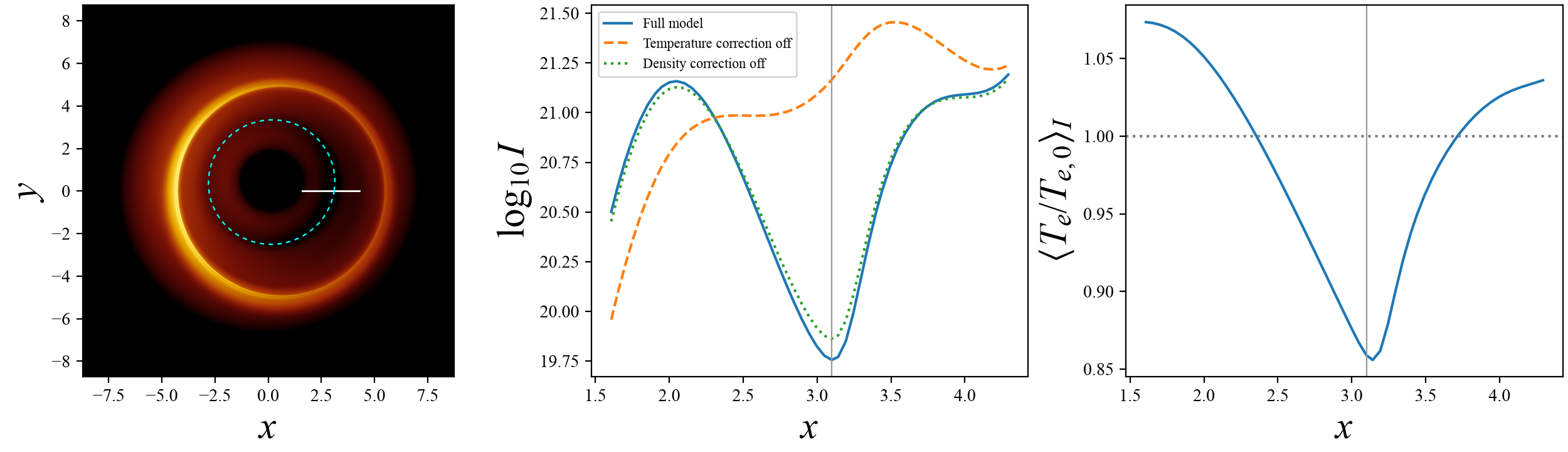}
    \caption{The dark band for $a=0.9$, $\lambda=0.1$, and
    $\theta_o=17^\circ$ at $230\,\mathrm{GHz}$.
    The left panel shows the image in the fiducial model.
    The dashed cyan curve marks the dark band, and the white segment
    indicates the horizontal cut at $y=0$.
    The middle panel compares three intensity profiles along this cut.
    The solid blue curve shows the fiducial model, the dashed orange
    curve uses the Kerr electron temperature, and the dotted green
    curve uses the Kerr transport factor in the density calculation.
    The right panel shows the intensity-weighted mean temperature ratio
    $\langle T_e/T_{e,0}\rangle_I$ along the cut.
    The horizontal dotted line marks unity.
    In the middle and right panels, the gray vertical line marks
    the position of the intensity minimum in the fiducial model,
    $x_{\rm v}\simeq3.10$.}
    \label{fig:dark_band}
\end{figure*}

 To isolate the effects of the density and temperature corrections, we vary these quantities one at a time while keeping the photon trajectories, fluid four-velocity, and magnetic field fixed.
The resulting intensity profiles are shown in the middle panel
of Fig.~\ref{fig:dark_band}.
For the dashed orange curve, we keep the density unchanged and use
the Kerr temperature $T_{e,0}(r)=T_iN_0(r)^{\gamma_T}$,
where $N_0=K_+/K$ is the Kerr transport factor.
For the dotted green curve, we keep the temperature unchanged and use
$n_h(\ell)N_0$ for the density, retaining the same streamline label $\ell$.
In both cases, we recompute the emission and absorption along the same rays.
Restoring the Kerr temperature increases the intensity at
$x_{\rm v}$ by a factor of about $26$ and removes the minimum.
Changing the density alone increases the intensity by only
$28\%$, leaving the minimum clearly visible.
The temperature correction therefore accounts for most of the
intensity depression within the dark band.

To see why the temperature correction has a stronger effect within
the band, we examine the rays along the white segment.
For each screen position $x$, we define the intensity-weighted
mean of a local quantity $Q$ along the corresponding ray as
\begin{align}
 \langle Q\rangle_I(x)
 =\frac{\displaystyle\int_{\mathrm{ray}(x)}
 Q\,\dd I_{\nu_o}^{\rm fid}}
 {\displaystyle\int_{\mathrm{ray}(x)}\dd I_{\nu_o}^{\rm fid}} \,.
 \label{eq:band_weight}
\end{align}
Here $\dd I_{\nu_o}^{\rm fid}=\nu_o g_{\rm red}^2 j_\nu e^{-\tau(\xi,\xi_o)}\,\dd\xi$ is the local contribution to the
observed specific intensity in the fiducial model from Eq.~\eqref{eq:intensity},
and $\mathrm{ray}(x)$ denotes the ray through position $x$ on the horizontal cut.
The right panel of Fig.~\ref{fig:dark_band} shows this weighted mean
for $Q=T_e/T_{e,0}$, where the electron temperatures in the perturbed
and Kerr flows are evaluated at the same position along each ray.
The weighted mean temperature ratio reaches a minimum near
the dark band and falls to $0.859$ at $x_{\rm v}$,
corresponding to a reduction of about $14\%$ relative to Kerr.

These temperature differences affect the synchrotron emission at the
observed frequency.
The rays, fluid four-velocity, and magnetic field are held fixed
in the comparisons above, so the comoving frequency $\nu$ and the
perpendicular field component $B_\perp$ are also fixed at each point.
A lower electron temperature reduces the characteristic synchrotron
frequency, $\nu_{\rm syn}\propto\Theta_e^2 B_\perp$.
At fixed $\nu$, the dimensionless ratio $X\propto\nu/\nu_{\rm syn}$ in Eq.~\eqref{eq:emissivity} therefore
increases, reducing the exponential factor $\exp(-X^{1/3})$
in the emissivity.
The intensity comparison shows that, at $230\,\mathrm{GHz}$,
the temperature correction suppresses emission along the ray through
the minimum more strongly than along neighboring rays,
producing the local dark band.

Substituting the expansion
$N=N_0(1+\lambda\mathcal N_1)+\ord(\lambda^2)$
from Eq.~\eqref{eq:N1} into $T_e=T_iN^{\gamma_T}$,
we obtain the relative change in the electron temperature
\begin{align}
 \frac{T_e(r,\theta)-T_{e,0}(r)}{T_{e,0}(r)}
 &=\gamma_T\,\lambda\mathcal N_1(r,\theta)
 +\ord(\lambda^2) \nonumber\\
 &=\frac{7}{11}\lambda\mathcal N_1(r,\theta)
 +\ord(\lambda^2).
\end{align}
Here the coefficient $\gamma_T=7/11$ follows from the adiabatic
relation for $z=20$, while $\lambda\mathcal N_1$ describes the
first-order relative correction to the density transport factor.
For $\lambda>0$, the sign of the first-order temperature correction
is set by $\mathcal N_1$, and its magnitude is proportional to
$\lambda$ at fixed position and spin.
In emitting regions where $\mathcal N_1<0$,
increasing the coupling thus lowers the temperature further
relative to its Kerr value.
At fixed $\nu$ and $B_\perp$, we have $X\propto T_e^{-2}$,
so the temperature correction gives
\begin{equation}
 \left.\delta\ln X\right|_{\nu,B_\perp}
 =-2\,\delta\ln T_e
 =-\frac{14}{11}\lambda\mathcal N_1+\ord(\lambda^2).
\end{equation}
A positive coupling therefore strengthens the exponential
suppression of the emissivity in regions where $\mathcal N_1<0$.
 To understand why this suppression is particularly strong
within the dark band, we next examine the individual
contributions to $\mathcal N_1$.

\subsection{Geometric origin of the temperature correction}
\label{sec:band-geometry}

To identify the dominant contribution to the negative transport
correction, we write Eq.~\eqref{eq:N1} as $\mathcal N_1=\eta_+-\eta+H+J$, where
\begin{align}
 H&=f_H(K'/K)_+\,,\quad
 J=\frac{1}{\sin\theta}\partial_\theta(\sin\theta\,\chi).
 \label{eq:band_terms}
\end{align}
Here $\eta=\bar g^{\mu\nu}h_{\mu\nu}/2+u_1^r/u_0^r$
is the coefficient of the first-order relative correction to
the radial flux factor $D(-u^r)$, and the subscript $+$
denotes evaluation at the background outer horizon $r=r_+$.
The combination $\eta_+-\eta$ measures the difference between the corrections
to the radial flux factor at the horizon and at the emission point,
while $H$ accounts for the radial displacement of the horizon.
The last term $J$ arises from the angular Jacobian of the
streamline mapping,
$(\sin\ell/\sin\theta)\partial_\theta\ell
=1+\lambda J+\ord(\lambda^2)$,
and describes the convergence or divergence of stream tubes
due to polar deflection.

\begin{figure}[t]
 \centering
 \includegraphics[width=\columnwidth]{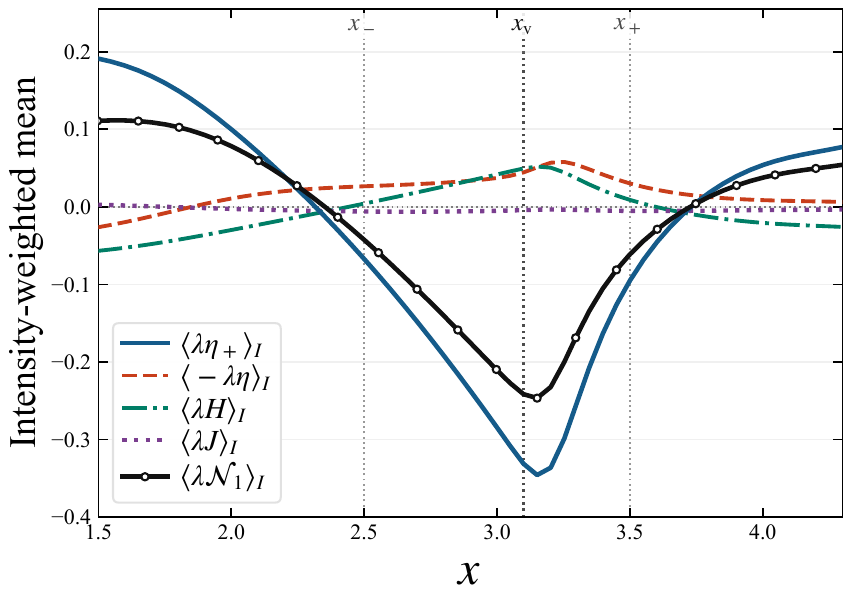}
 \caption{Intensity-weighted mean transport correction
$\langle\lambda\mathcal N_1\rangle_I$ and its individual
contributions along the horizontal cut $y=0$ for
$a=0.9$, $\lambda=0.1$, $\theta_o=17^\circ$, and
$\nu_o=230\,\mathrm{GHz}$.
The vertical dotted lines mark $x_-=2.50$, $x_{\rm v}=3.10$,
and $x_+=3.50$.}
 \label{fig:transport_profiles}
\end{figure}

Figure~\ref{fig:transport_profiles} shows the intensity-weighted
mean of each contribution along the horizontal cut $y=0$,
calculated using Eq.~\eqref{eq:band_weight}.
The total transport correction $\langle\lambda\mathcal N_1\rangle_I$
exhibits a pronounced minimum near the dark band,
consistent with the weighted mean temperature ratio in the right panel of Fig.~\ref{fig:dark_band}.
The variation of $\langle\lambda\mathcal N_1\rangle_I$
across the band is dominated by
$\langle\lambda\eta_+\rangle_I$, indicating that $\eta_+$
is primarily responsible for the temperature contrast.

The influence of $\eta_+$ on the electron temperature in the
emitting region can be understood from particle number conservation
and adiabatic compression.
Evaluating Eq.~\eqref{eq:fluxpair} at the perturbed outer horizon
and using the boundary condition
$(\partial_\theta\ell+r_H'\partial_r\ell)_H=1$,
we obtain
\begin{equation}
 \mathcal F(\ell)
 =n_h(\ell)\left[-D(u^r-r_H'u^\theta)\right]_{H,\ell}.
\end{equation}
Since $r_H'u^\theta=\ord(\lambda^2)$, expanding the radial flux
factor $D(-u^r)$ at the perturbed horizon gives
\begin{equation}
 \mathcal F(\ell)
 =n_h(\ell)K_+\sin\ell\,
 \big\{1+\lambda[\eta_+(\ell)+H(\ell)]\big\}
 +\ord(\lambda^2).
 \label{eq:band_flux}
\end{equation}
For a fixed horizon density distribution, the first-order relative correction to the particle flux is $\lambda(\eta_++H)$. Along the ray through $x_{\rm v}$, its intensity-weighted mean is approximately $-0.28$ (Fig.~\ref{fig:transport_profiles}), indicating a smaller particle flux than in Kerr.

The particle flux is conserved along each stream tube.
From Eq.~\eqref{eq:fluxpair}, the number density in the emitting
region is given by
$n=\mathcal F(\ell)\partial_\theta\ell/[D(-u^r)]$.
The terms $-\eta$ and $J$ account for changes in the local
radial flux factor and the solid angle of the stream tube,
respectively.
As shown in Fig.~\ref{fig:transport_profiles}, these local transport terms only partly offset the reduction in particle flux, so the intensity-weighted mean of $\lambda\mathcal N_1$ remains negative. For the same horizon density $n_h(\ell)$, the emitting gas contributing to the dark band therefore has a lower density and a smaller transport factor $N=n/n_h(\ell)$ than in Kerr.

This result has a simple interpretation in terms of adiabatic
compression.
For a fixed horizon density, a lower density in the emitting
region implies that the gas undergoes greater compression
as it falls from the emission point to the horizon.
Since $T_e\propto n^{\gamma_T}$ along each streamline,
greater compression leads to a larger increase in temperature.
Thus, for the same horizon electron temperature $T_i$,
the electron temperature in the emitting region associated
with the dark band is lower in the perturbed spacetime than in Kerr.
The decomposition of $\mathcal N_1$ into $\eta_+$, $-\eta$, $H$, and $J$ depends on the coordinate choice. However, integrating the continuity equation $\nabla_\mu(nu^\mu)=0$ along a streamline from the emission point $\tau_{\rm em}$ to the horizon $\tau_H$ yields $\ln N=\int_{\tau_{\rm em}}^{\tau_H}(\nabla_\mu u^\mu)\,\dd\tau$, where $\tau$ is the fluid proper time. For fixed physical endpoints and uniform horizon temperature, the cumulative compression factor $N$ and the resulting temperature reduction are therefore coordinate-invariant geometric effects.

So far, we have focused on the horizontal cut through the
right side of the image.
To determine whether the same mechanism accounts for the
entire dark band, we now examine the intensity, temperature,
and transport corrections at different azimuthal angles
$\varphi$ on the observer's screen (measured counterclockwise from the $+x$ axis).

\begin{figure*}[t]
 \centering
 \includegraphics[width=0.8\textwidth]{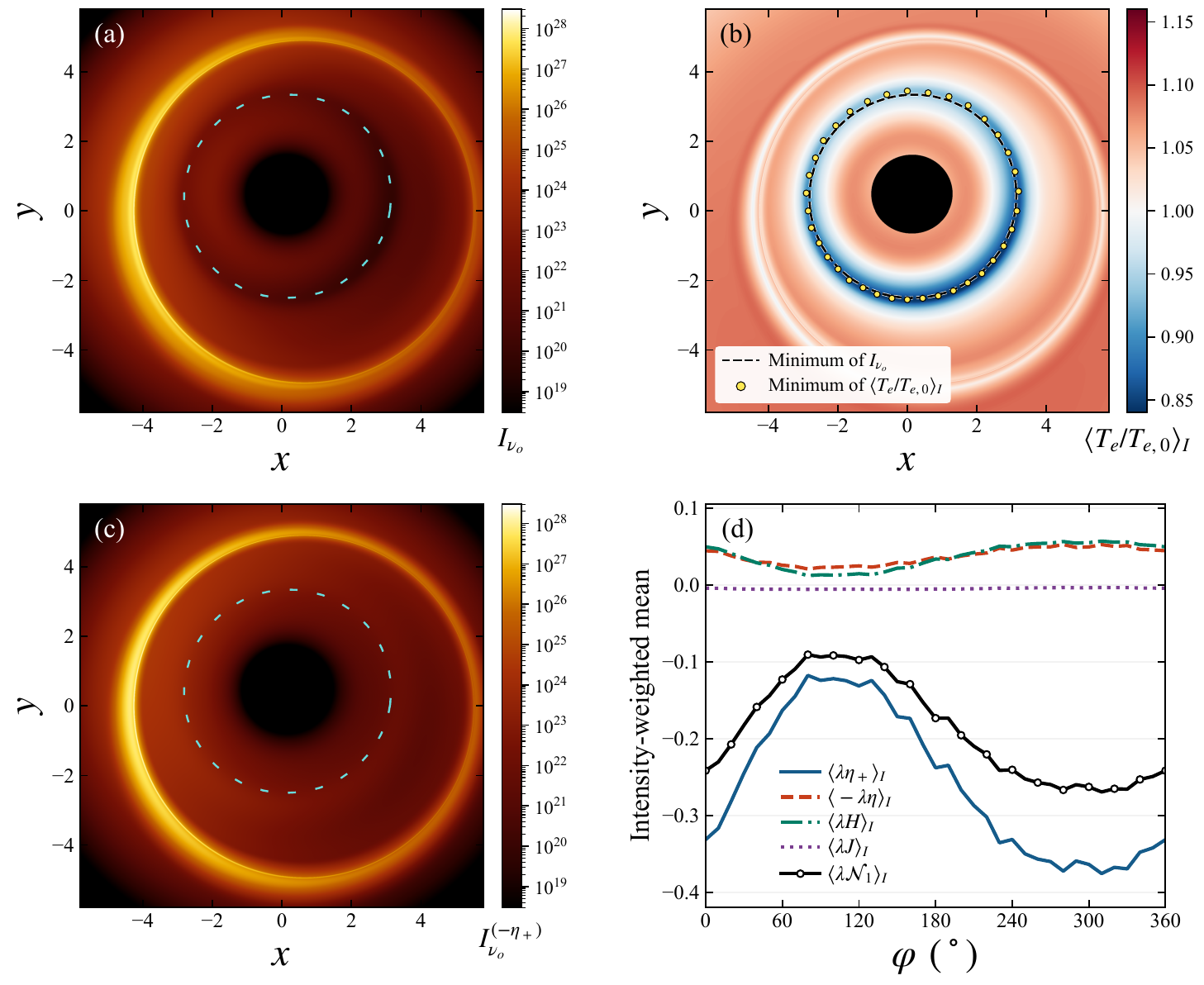}
	 \caption{
	 Effect of the $\eta_+$ contribution to the electron temperature on the dark band.
 (a)~Specific intensity in the fiducial model.
 The dashed cyan curve traces the radial intensity minima
 at different azimuthal angles.
 (b)~The intensity-weighted mean temperature ratio
 $\langle T_e/T_{e,0}\rangle_I$.
 The dashed black curve marks the dark band in panel~(a),
 and the yellow dots indicate the radial minima of the weighted
 mean temperature ratio at the sampled azimuthal angles.
 The central region whose intensity falls below the lower color-scale cutoff of panel~(a) is masked in black.
 (c)~Specific intensity $I_{\nu_o}^{(-\eta_+)}$ after removing the contribution of
 $\eta_+$ to the electron temperature, with all other quantities
 held fixed.
 The dashed cyan curve marks the original position of
 the dark band.
 (d)~Intensity-weighted means of the individual transport
 corrections along the dark band in the fiducial model
 as functions of the screen azimuthal angle $\varphi$.}
 \label{fig:full_band}
\end{figure*}

As shown in Fig.~\ref{fig:full_band}(a), the dark band forms
a closed ring inside the bright ring.
The radial minima of the weighted mean temperature ratio
$\langle T_e/T_{e,0}\rangle_I$ closely follow the dark band
around the image, as shown in Fig.~\ref{fig:full_band}(b).
The ratio remains below unity along the entire band,
indicating a reduction in electron temperature relative
to the Kerr value in the corresponding emitting regions.
Figure~\ref{fig:full_band}(d) shows that the negative contribution
from $\eta_+$ dominates the transport correction along the entire
dark band.
To examine its effect on the image, we remove this contribution from the electron temperature.
Using the exponential transport factor $N=N_0\exp(\lambda\mathcal N_1)$, we replace $T_e$ by
$T_e\exp(-\gamma_T\lambda\eta_+)$.
We then recompute the synchrotron emission and absorption
while keeping the density, magnetic field, fluid four-velocity,
and photon trajectories unchanged.
As shown in Fig.~\ref{fig:full_band}(c), the intensity along
the original dark band increases by factors of $13$ to $98$,
and the dark band disappears.

In summary, for a uniform and fixed horizon temperature, the enhanced adiabatic
compression due to the cubic curvature correction lowers the electron
temperature in the emitting region relative to Kerr.
The resulting suppression of thermal synchrotron emission produces
a closed dark band inside the bright ring.

\subsection{Effect of thermodynamic boundary conditions}
\label{sec:band-boundary}

Our explanation of the dark band relies on the assumption of
a prescribed density distribution and a uniform electron
temperature on the horizon.
To assess how sensitive the dark band is to this assumption,
we consider alternative thermodynamic boundary conditions
for the accretion flow.

In the ballistic approximation, the transport factor $N$
is determined by the velocity field and is independent of
the thermodynamic boundary conditions.
We now consider different distributions of the horizon density
$n_h(\ell)$ and electron temperature $T_{e,h}(\ell)$.
Since the adiabatic relation gives
$T_e=T_{e,h}(\ell)N^{\gamma_T}$,
changing the horizon density alone leaves the electron
temperature unchanged throughout the flow.
In the following comparisons, we keep the photon trajectories,
fluid four-velocity, and magnetic field fixed and recompute
the emission and absorption for each choice of boundary conditions.

To compare the intensity contrast across the dark band under
different boundary conditions, we define the two intensity ratios
\begin{equation}
 R_\pm(\lambda)
 =\frac{I_{\nu_o}(x_{\rm v},0;\lambda)}
 {I_{\nu_o}(x_\pm,0;\lambda)}.
 \label{eq:band_ratios}
\end{equation}
Here we keep the three screen positions $x_{\rm v}$ and $x_\pm$
fixed in all comparisons.
For the fiducial model with $\lambda=0.1$, we find
$(R_-,R_+)=(0.122,0.103)$.

\begin{figure}[t]
 \centering
 \includegraphics[width=\columnwidth]{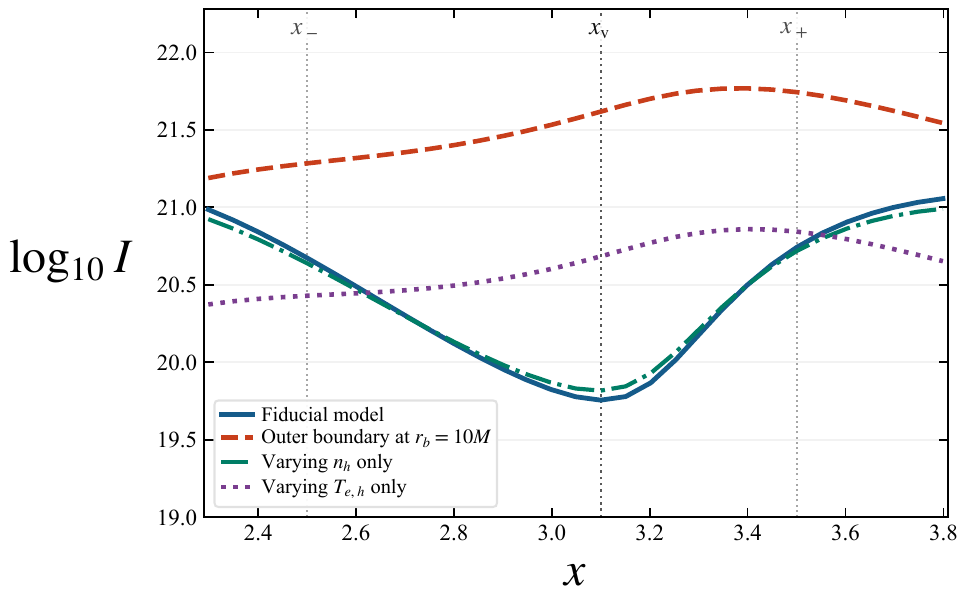}
 \caption{Horizontal intensity profiles at $y=0$ for different
 thermodynamic boundary conditions, with $a=0.9$, $\lambda=0.1$,
 $\theta_o=17^\circ$, and $\nu_o=230\,\mathrm{GHz}$.
 The solid blue curve shows the fiducial model.
 The dashed red curve corresponds to imposing the density and
 temperature of the Kerr background solution on an outer sphere
 at $r_b=10M$.
 The dash-dotted green curve shows the effect of redistributing
 the horizon density at fixed total particle flux and uniform
 horizon temperature.
 The dotted purple curve shows the effect of varying the angular
 distribution of the horizon temperature at fixed horizon density.
 The vertical dotted lines mark $x_-=2.50$, $x_{\rm v}=3.10$,
 and $x_+=3.50$.}
 \label{fig:boundary_controls}
\end{figure}

Since the gas accretes from large radii, we first consider
a model in which the Kerr and perturbed flows have the same
density and temperature distributions on an outer sphere
$r=r_b$ outside the main emitting region.

Let $\ell_b$ denote the polar angle at which a streamline crosses
this sphere, and let $n_b(\ell_b)$ and $T_{e,b}(\ell_b)$
be the number density and electron temperature there.
Taking the outer sphere as the reference surface, the density
transport factor along the same streamline becomes
\begin{equation}
 N_b(r,\theta)
 \equiv\frac{n(r,\theta)}{n_b(\ell_b)}
 =\frac{N(r,\theta)}{N(r_b,\ell_b)}.
\end{equation}
We expand $N_b=(K_b/K)(1+\lambda\mathcal N_{1,b})
+\ord(\lambda^2)$, where $K_b=K(r_b)$.
Since $\ell_b=\theta+\ord(\lambda)$ and $N_0$ depends only
on $r$, the first-order correction is
\begin{align}
 \mathcal N_{1,b}(r,\theta)
 &=\mathcal N_1(r,\theta)-\mathcal N_1(r_b,\theta)
 \nonumber\\
 &=\eta(r_b,\theta)-\eta(r,\theta)
 \nonumber\\
 &\quad+J(r,\theta)-J(r_b,\theta).
 \label{eq:band_outer}
\end{align}
Both $\eta_+$ and the horizon displacement term $H$ cancel
at first order.

This cancellation has a simple physical interpretation.
When the horizon temperature is fixed, the temperature at the
emission point depends on the compression of the gas between
that point and the horizon.
When the temperature is fixed at the outer sphere, it depends
instead on the compression between the outer sphere and the
emission point.
Since the cubic curvature correction is strongest near the
horizon, its effect on the compression between the outer
sphere and the emitting region is relatively small.
Imposing the same temperature at the outer sphere therefore
reduces the temperature difference between the perturbed and
Kerr flows in the emitting region.

Specifically, we prescribe the density and temperature at
$r=r_b$ using the Kerr background solution,
\begin{equation}
 n_b(\ell_b)=n_h^{(0)}(\ell_b)\frac{K_+}{K_b},
 \qquad
 T_{e,b}=T_i\left(\frac{K_+}{K_b}\right)^{\gamma_T},
\end{equation}
where $n_h^{(0)}$ is the Gaussian distribution in
Eq.~\eqref{eq:boundary}.
This choice ensures that the two boundary prescriptions yield
the same flow in the Kerr limit.
In the perturbed spacetime, the number density and electron
temperature are then given by $n=n_b(\ell_b)N_b$ and
$T_e=T_{e,b}N_b^{\gamma_T}$.
As shown by the dashed red curve in
Fig.~\ref{fig:boundary_controls}, for $r_b=10$ the intensity
at $x_{\rm v}$ increases by a factor of about $73$ relative
to the fiducial model.
The ratio $R_-$ increases to $2.152$, and the original intensity
minimum disappears.

However, imposing boundary conditions at the outer sphere changes
both the density and temperature distributions and may also
alter the total particle flux.
The comparison above therefore does not establish which of
these changes is responsible for the disappearance of the band.
To isolate the effects of the horizon density and temperature
distributions, we vary them separately in the fiducial model
while keeping the total inward particle flux
$\dot N=2\pi\int_0^\pi\mathcal F(\ell)\,\dd\ell$ fixed.

To compensate for the angular variation introduced by the
transport correction at $r_b=10$, we define
\begin{align}
 w(\ell)=C\exp[-\lambda\mathcal N_1(r_b,\ell)]\,, \quad
 C=\frac{\displaystyle\int_0^\pi
 \mathcal F(\ell)\,\dd\ell}
 {\displaystyle\int_0^\pi
 \mathcal F(\ell)e^{-\lambda\mathcal N_1(r_b,\ell)}\,\dd\ell}.
 \label{eq:band_w}
\end{align}
Here $\mathcal N_1(r_b,\ell)$ denotes the transport correction
evaluated at $r=r_b$ and $\theta=\ell$.
Since $\ell_b=\ell+\ord(\lambda)$, replacing $\ell_b$ by $\ell$
in the exponent is valid to first order.
Since $\mathcal F(\ell)$ is proportional to $n_h(\ell)$,
the normalization constant $C$ ensures that the total particle
flux remains unchanged when $n_h$ is multiplied by $w$.

First, we retain the uniform horizon temperature $T_{e,h}=T_i$
and replace the horizon density by
$\widetilde n_h(\ell)=w(\ell)n_h(\ell)$.
This redistributes the particle flux among the stream tubes
but leaves the electron temperature unchanged.
The dash-dotted green curve in Fig.~\ref{fig:boundary_controls}
shows that the intensity at $x_{\rm v}$ increases by only
$15\%$, with $(R_-,R_+)=(0.152,0.125)$.
The dark band remains clearly visible.

Next, we keep the horizon density fixed and replace the horizon
temperature by $\widetilde T_{e,h}(\ell)=T_iw(\ell)^{\gamma_T}$.
The particle flux carried by each stream tube now remains unchanged,
while the electron temperature at the outer sphere satisfies
\begin{align}
 \frac{\widetilde T_e(r_b,\theta)}{T_{e,0}(r_b)}
 &=C^{\gamma_T}\exp\!\Big\{\gamma_T\lambda
 \big[\mathcal N_1(r_b,\theta) -\mathcal N_1(r_b,\ell)\big]\Big\}
 \nonumber\\
 &=C^{\gamma_T}+\ord(\lambda^2),
\end{align}
where we have used $\ell=\theta+\ord(\lambda)$ in the last step.
This choice of horizon temperature therefore removes the angular
dependence of the electron temperature at $r_b$ to first order.
As shown by the dotted purple curve in
Fig.~\ref{fig:boundary_controls}, the intensity at $x_{\rm v}$
increases by a factor of $8.47$ relative to the fiducial model,
$R_-$ increases to $1.793$, and the original intensity minimum
disappears.
Note that $\widetilde T_{e,h}(\ell)=T_iw(\ell)^{\gamma_T}$ changes both the overall temperature scale (raising the equatorial horizon temperature to $w(\pi/2)^{\gamma_T}T_i\simeq 1.148\,T_i$) and its angular profile across streamlines. To verify that the disappearance of the band is driven by the angular variation rather than an overall temperature increase, we tested the two effects separately. Raising the horizon temperature uniformly to $1.148\,T_i$ across all streamlines leaves the local minimum intact, whereas keeping the equatorial temperature fixed at $T_i$ and applying only the angular modulation $\widetilde T_{e,h}(\ell)=T_i[w(\ell)/w(\pi/2)]^{\gamma_T}$ still removes the minimum.

This result shows that an appropriate angular variation of the horizon temperature
can reduce the temperature contrast arising from differences in adiabatic compression
between streamlines.
The formation of the dark band thus depends on both the
near-horizon geometry and the thermodynamic boundary conditions
of the accretion flow.

\subsection{Dependence of the dark band contrast on the coupling}
\label{sec:band-coupling}

We now return to the fiducial boundary conditions and examine
how the dark band develops as the coupling $\lambda$ increases.

\begin{figure*}[t]
 \centering
 \includegraphics[width=.88\textwidth]{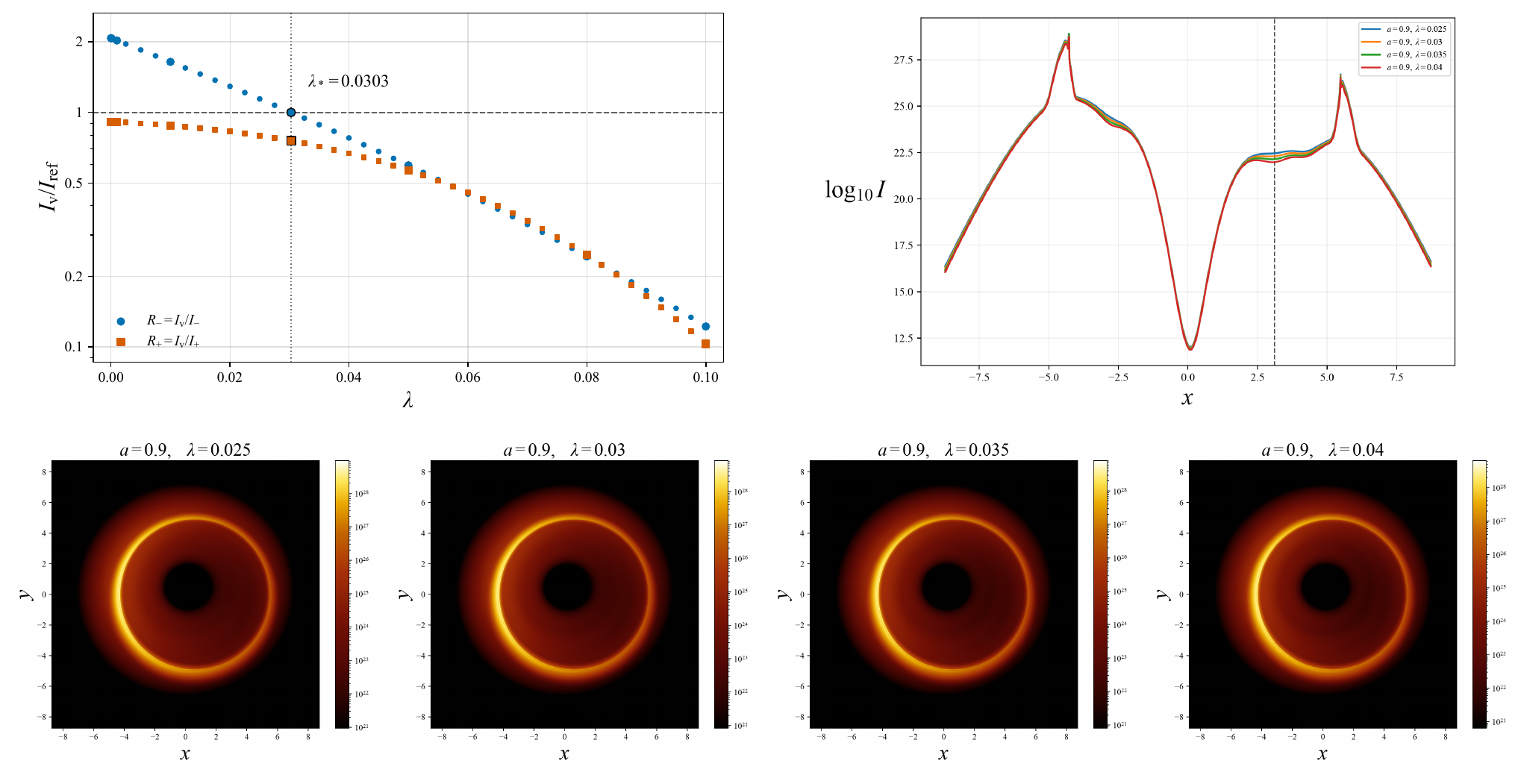}
 \caption{Dependence of the dark band contrast on the coupling
 $\lambda$ for $a=0.9$, $\theta_o=17^\circ$, and
 $\nu_o=230\,\mathrm{GHz}$.
 The upper left panel shows the intensity ratios $R_-=I_{\rm v}/I_-$ (circles)
 and $R_+=I_{\rm v}/I_+$ (squares) defined in Eq.~\eqref{eq:band_ratios}, where $I_{\rm v}$ and $I_{\rm ref}\in\{I_-,I_+\}$ denote the specific intensities at $x_{\rm v}$ and $x_\pm$.
 The horizontal dashed line marks unity, and the vertical dotted
 line indicates the intensity crossover $\lambda_*$ defined by $R_-=1$.
 The upper right panel shows the horizontal intensity profiles
 for four values of $\lambda$ near $\lambda_*$.
 The vertical dashed line marks $x_{\rm v}=3.10$.
 The lower panels show the images on a logarithmic intensity
 scale for $\lambda=0.025$, $0.030$, $0.035$, and $0.040$
 from left to right.}
 \label{fig:dark_band_ratios}
\end{figure*}

The upper left panel of Fig.~\ref{fig:dark_band_ratios}
shows the intensity ratios $R_-$ and $R_+$ as functions
of $\lambda$ for $a=0.9$, $\theta_o=17^\circ$, and
$\nu_o=230\,\mathrm{GHz}$.
Both intensity ratios decrease monotonically over $0\leq\lambda\leq0.1$. The ratio $R_+$ remains below unity throughout this range, whereas the intensities at the two fixed positions $x_{\rm v}$ and $x_-$ become equal ($R_-=1$, with $R_+\simeq0.756$) at $\lambda_*\simeq0.0303$. This crossover value depends on the chosen reference positions and does not define a sharp onset of the dark band. Between the Kerr case and $\lambda=0.1$, $(R_-,R_+)$ decreases from $(2.074,0.911)$ to $(0.122,0.103)$, and both ratios remain below unity for $\lambda>\lambda_*$.

The horizontal cuts in the upper right panel of
Fig.~\ref{fig:dark_band_ratios} illustrate how the intensity
profile changes near $\lambda_*$.
At small positive coupling, the intensity at $x_{\rm v}$
decreases relative to both reference points but remains higher
than at the inner one.
As the coupling increases, the stronger suppression of the
emission near $x_{\rm v}$ reverses the intensity ordering between $x_{\rm v}$ and $x_-$ and carves out a pronounced local minimum in the horizontal profile.

The lower panels show how this change in contrast appears
in the images.
The dark band is difficult to distinguish at $\lambda=0.025$,
becomes faintly visible at $\lambda=0.030$ and $0.035$,
and is clearer at $\lambda=0.040$.
Thus, the temperature correction already weakens the emission
at small coupling. As $\lambda$ increases, the dark band emerges gradually and becomes progressively more distinct.

\section{Summary}
\label{sec:sum}

We have extended the ballistic magnetofluid model to rotating black holes in parity-even cubic gravity, using an analytic metric that retains the full spin dependence at first order in the coupling. We derived the corresponding self-consistent first-order corrections to the fluid four-velocity, particle number density, electron temperature, and comoving magnetic field. From these profiles, we computed $230\,\mathrm{GHz}$ thermal synchrotron images across spins, inclinations, and couplings.

For small couplings, the accretion flow profiles and disk images remain close to their Kerr counterparts.
In this regime, the image morphology depends mainly on spin and viewing inclination.
For larger positive couplings, the position of the bright ring changes little, but its peak specific intensity decreases substantially.
At the same time, a distinct dark band appears between the bright ring and the central dark region.
For $a=0.9$, $\theta_o=17^\circ$, and $\lambda=0.1$,
the peak intensity of the bright ring is roughly an order of magnitude lower than in the Kerr image,
and the dark band forms a closed ring.

By examining the density and temperature corrections separately,
we find that the dark band arises primarily from a decrease
in electron temperature.
For a given horizon density distribution, the cubic curvature
correction reduces the particle flux carried by the stream tubes
that contribute most of the radiation within the band.
This reduction leads to a lower density in the emitting region
and hence stronger adiabatic compression as the gas falls toward
the horizon.
For the same horizon temperature, the electron temperature
in the emitting region is therefore lower than in Kerr.
The characteristic synchrotron frequency consequently shifts
to lower values, enhancing the exponential suppression
of thermal synchrotron emission at the observed frequency.

Under the assumed horizon boundary conditions, the dark band
becomes progressively darker relative to its surroundings
as the positive coupling increases.
However, when the density and temperature are fixed to their
Kerr values on a sphere outside the main emitting region,
the intensity minimum disappears.
Further comparisons at fixed total particle flux show that
redistributing the horizon density has little effect on the band.
In contrast, an appropriate angular variation of the horizon
temperature can compensate for the temperature differences
induced by adiabatic compression and remove the band.
Its formation thus depends on both near-horizon geometry and accretion-flow thermodynamic boundary conditions.

Recent work by Li et al. has demonstrated how higher-curvature corrections to the Kerr geometry can modify black hole critical curves~\cite{Li:2026rkf}. Our results show that such corrections can also produce new features within the image by altering the thermodynamic properties of the accretion flow. The intensity distribution inside the bright ring may therefore provide complementary information about strong-field gravity beyond conventional shadow observables.
Extracting this information requires accounting for uncertainties in the thermodynamic properties of the accretion flow.
Recent advances in Bayesian black hole imaging have demonstrated the feasibility of inferring black hole and accretion-flow
parameters from interferometric observations~\cite{Chang:2024cbi,Janssen:2025rbl}.
Future work will explore joint constraints on the cubic-gravity coupling and the accretion-flow parameters using these thermodynamic signatures in black hole images.

\emph{\textbf{Acknowledgements}.---}
We thank Prof.~Bin Chen, Dongjun Li and Jierui Hu for the insightful and constructive comments. This work was partly supported by the National Natural Science Foundation of China~(NSFC) under Grants No.~12575069, No.~12325302, No.~12647150, No.~12605115, and No.~12547123. This work is also supported by High-performance Computing Platform of Peking University.

\emph{\textbf{Statement on the Use of AI}.---}
All scientific ideas, theoretical modeling and calculations were developed by the authors. AI-assisted tools such as Large Language Models and BootLoops~\cite{Schwartz2026BootLoops, Schwartz:2026afx} were used exclusively for language polishing and consistency checks. The authors reviewed and verified all AI-assisted revisions and take full responsibility for the manuscript.

\bibliography{scibib}

@article{Schwartz:2026afx,
    author = "Schwartz, Matthew D.",
    title = "{BootLoops: an LLM-driven toolkit for exact quantitative science}",
    eprint = "2610.02286",
    archivePrefix = "arXiv",
    primaryClass = "hep-ph",
    month = "10",
    year = "2026",
    journal = ""
}

@misc{Schwartz2026BootLoops,
  author       = {Schwartz, Matthew D.},
  title        = {{BootLoops 1.0}},
  year         = {2026},
  howpublished = {\url{https://bootloops.ai}},
  doi          = {10.5281/zenodo.23164512}
}

@article{Hou:2022gge,
    author = "Hou, Yehui and Liu, Peng and Guo, Minyong and Yan, Haopeng and Chen, Bin",
    title = "{Multi-level images around Kerr{\textendash}Newman black holes}",
    eprint = "2203.02755",
    archivePrefix = "arXiv",
    primaryClass = "gr-qc",
    doi = "10.1088/1361-6382/ac8860",
    journal = "Class. Quant. Grav.",
    volume = "39",
    number = "19",
    pages = "194001",
    year = "2022"
}

@article{Wan:2026lca,
    author = "Wan, Xi and Zhang, Zhenyu and Wei, Fang-Stars and Hou, Yehui and Chen, Bin",
    title = "{Critical behavior of photon rings in Kerr-Bertotti-Robinson spacetime}",
    eprint = "2603.25049",
    archivePrefix = "arXiv",
    primaryClass = "gr-qc",
    doi = "10.1103/fyky-bkbg",
    journal = "Phys. Rev. D",
    volume = "114",
    number = "4",
    pages = "044005",
    year = "2026"
}

@article{Hou:2022eev,
    author = "Hou, Yehui and Zhang, Zhenyu and Yan, Haopeng and Guo, Minyong and Chen, Bin",
    title = "{Image of a Kerr-Melvin black hole with a thin accretion disk}",
    eprint = "2206.13744",
    archivePrefix = "arXiv",
    primaryClass = "gr-qc",
    doi = "10.1103/PhysRevD.106.064058",
    journal = "Phys. Rev. D",
    volume = "106",
    number = "6",
    pages = "064058",
    year = "2022"
}

@article{Zhang:2023bzv,
    author = "Zhang, Zhenyu and Hou, Yehui and Guo, Minyong",
    title = "{Observational signatures of rotating black holes in the semiclassical gravity with trace anomaly*}",
    eprint = "2305.14924",
    archivePrefix = "arXiv",
    primaryClass = "gr-qc",
    doi = "10.1088/1674-1137/ad432b",
    journal = "Chin. Phys. C",
    volume = "48",
    number = "8",
    pages = "085106",
    year = "2024"
}

@article{Hioki:2009na,
    author = "Hioki, Kenta and Maeda, Kei-ichi",
    title = "{Measurement of the Kerr Spin Parameter by Observation of a Compact Object's Shadow}",
    eprint = "0904.3575",
    archivePrefix = "arXiv",
    primaryClass = "astro-ph.HE",
    reportNumber = "WU-AP-299-09",
    doi = "10.1103/PhysRevD.80.024042",
    journal = "Phys. Rev. D",
    volume = "80",
    pages = "024042",
    year = "2009"
}

@article{Gralla:2019drh,
    author = "Gralla, Samuel E. and Lupsasca, Alexandru",
    title = "{Lensing by Kerr Black Holes}",
    eprint = "1910.12873",
    archivePrefix = "arXiv",
    primaryClass = "gr-qc",
    doi = "10.1103/PhysRevD.101.044031",
    journal = "Phys. Rev. D",
    volume = "101",
    number = "4",
    pages = "044031",
    year = "2020"
}

@article{Gelles:2021kti,
    author = "Gelles, Zachary and Himwich, Elizabeth and Palumbo, Daniel C. M. and Johnson, Michael D.",
    title = "{Polarized image of equatorial emission in the Kerr geometry}",
    eprint = "2105.09440",
    archivePrefix = "arXiv",
    primaryClass = "gr-qc",
    doi = "10.1103/PhysRevD.104.044060",
    journal = "Phys. Rev. D",
    volume = "104",
    number = "4",
    pages = "044060",
    year = "2021"
}

@article{EventHorizonTelescope:2021btj,
    author = "Akiyama, Kazunori and others",
    collaboration = "Event Horizon Telescope",
    title = "{The Polarized Image of a Synchrotron-emitting Ring of Gas Orbiting a Black Hole}",
    eprint = "2105.01804",
    archivePrefix = "arXiv",
    primaryClass = "astro-ph.HE",
    reportNumber = "FERMILAB-PUB-21-848-PPD",
    doi = "10.3847/1538-4357/abf117",
    journal = "Astrophys. J.",
    volume = "912",
    number = "1",
    pages = "35",
    year = "2021"
}

@article{Chael:2021rjo,
    author = "Chael, Andrew and Johnson, Michael D. and Lupsasca, Alexandru",
    title = "{Observing the Inner Shadow of a Black Hole: A Direct View of the Event Horizon}",
    eprint = "2106.00683",
    archivePrefix = "arXiv",
    primaryClass = "astro-ph.HE",
    doi = "10.3847/1538-4357/ac09ee",
    journal = "Astrophys. J.",
    volume = "918",
    number = "1",
    pages = "6",
    year = "2021"
}

@article{EventHorizonTelescope:2021srq,
    author = "Akiyama, Kazunori and others",
    collaboration = "Event Horizon Telescope",
    title = "{First M87 Event Horizon Telescope Results. VIII. Magnetic Field Structure near The Event Horizon}",
    eprint = "2105.01173",
    archivePrefix = "arXiv",
    primaryClass = "astro-ph.HE",
    reportNumber = "FERMILAB-PUB-21-850-PPD",
    doi = "10.3847/2041-8213/abe4de",
    journal = "Astrophys. J. Lett.",
    volume = "910",
    number = "1",
    pages = "L13",
    year = "2021"
}

@article{Gammie:2003rj,
    author = "Gammie, Charles F. and McKinney, Jonathan C. and Toth, Gabor",
    title = "{HARM: A Numerical scheme for general relativistic magnetohydrodynamics}",
    eprint = "astro-ph/0301509",
    archivePrefix = "arXiv",
    doi = "10.1086/374594",
    journal = "Astrophys. J.",
    volume = "589",
    pages = "444--457",
    year = "2003"
}

@article{McKinney:2006dx,
    author = "McKinney, Jonathan C. and Narayan, Ramesh",
    title = "{Disk-Jet Coupling in Black Hole Accretion Systems I: General Relativistic Magnetohydrodynamical Models}",
    eprint = "astro-ph/0607575",
    archivePrefix = "arXiv",
    doi = "10.1111/j.1365-2966.2006.11301.x",
    journal = "Mon. Not. Roy. Astron. Soc.",
    volume = "375",
    pages = "513--530",
    year = "2007"
}

@article{Lindquist:1966igj,
    author = "Lindquist, Richard W.",
    title = "{Relativistic transport theory}",
    doi = "10.1016/0003-4916(66)90207-7",
    journal = "Annals Phys.",
    volume = "37",
    number = "3",
    pages = "487--518",
    year = "1966"
}

@article{Younsi:2012ha,
    author = "Younsi, Ziri and Wu, Kinwah and Fuerst, Steven V.",
    title = "{General relativistic radiative transfer: formulation and emission from structured tori around black holes}",
    eprint = "1207.4234",
    archivePrefix = "arXiv",
    primaryClass = "astro-ph.HE",
    doi = "10.1051/0004-6361/201219599",
    journal = "Astron. Astrophys.",
    volume = "545",
    pages = "A13",
    year = "2012"
}

@article{Leung_2011,
doi = {10.1088/0004-637X/737/1/21},
year = {2011},
month = {jul},
publisher = {The American Astronomical Society},
volume = {737},
number = {1},
pages = {21},
author = {Leung, Po Kin and Gammie, Charles F. and Noble, Scott C.},
title = {NUMERICAL CALCULATION OF MAGNETOBREMSSTRAHLUNG EMISSION AND ABSORPTION COEFFICIENTS},
journal = {The Astrophysical Journal},
}

@article{Blandford:1977ds,
    author = "Blandford, R. D. and Znajek, R. L.",
    title = "{Electromagnetic extractions of energy from Kerr black holes}",
    doi = "10.1093/mnras/179.3.433",
    journal = "Mon. Not. Roy. Astron. Soc.",
    volume = "179",
    pages = "433--456",
    year = "1977"
}

@article{Komissarov:2004ms,
    author = "Komissarov, S. S.",
    title = "{Electrodynamics of black hole magnetospheres}",
    eprint = "astro-ph/0402403",
    archivePrefix = "arXiv",
    doi = "10.1111/j.1365-2966.2004.07446.x",
    journal = "Mon. Not. Roy. Astron. Soc.",
    volume = "350",
    pages = "407",
    year = "2004"
}

@article{Pu:2018ute,
    author = "Pu, Hung-Yi and Broderick, Avery E.",
    title = "{Probing the innermost accretion flow geometry of Sgr A* with Event Horizon Telescope}",
    eprint = "1807.01817",
    archivePrefix = "arXiv",
    primaryClass = "astro-ph.HE",
    doi = "10.3847/1538-4357/aad086",
    journal = "Astrophys. J.",
    volume = "863",
    pages = "148",
    year = "2018"
}

@article{Vincent:2020dij,
    author = "Vincent, F. H. and Wielgus, M. and Abramowicz, M. A. and Gourgoulhon, E. and Lasota, J. -P. and Paumard, T. and Perrin, G.",
    title = "{Geometric modeling of M87* as a Kerr black hole or a non-Kerr compact object}",
    eprint = "2002.09226",
    archivePrefix = "arXiv",
    primaryClass = "gr-qc",
    doi = "10.1051/0004-6361/202037787",
    journal = "Astron. Astrophys.",
    volume = "646",
    pages = "A37",
    year = "2021"
}

@article{Chang:2024cbi,
    author = "Chang, Dominic O. and Johnson, Michael D. and Tiede, Paul and Palumbo, Daniel C. M.",
    title = "{Bayesian Black Hole Photogrammetry}",
    eprint = "2405.04749",
    archivePrefix = "arXiv",
    primaryClass = "astro-ph.HE",
    doi = "10.3847/1538-4357/ad6b28",
    journal = "Astrophys. J.",
    volume = "974",
    number = "1",
    pages = "143",
    year = "2024"
}

@article{Chan:2014nsa,
    author = {Chan, Chi-Kwan and Psaltis, Dimitrios and {\"O}zel, Feryal and Narayan, Ramesh and S{\k{a}}dowski, Aleksander},
    title = "{The Power of Imaging: Constraining the Plasma Properties of GRMHD Simulations using EHT Observations of Sgr A*}",
    eprint = "1410.3492",
    archivePrefix = "arXiv",
    primaryClass = "astro-ph.HE",
    doi = "10.1088/0004-637X/799/1/1",
    journal = "Astrophys. J.",
    volume = "799",
    number = "1",
    pages = "1",
    year = "2015",
    note = "[Erratum: Astrophys.J. 807, 114 (2015)]"
}

@article{Dhruv:2024igk,
    author = "Dhruv, Vedant and Prather, Ben and Wong, George N. and Gammie, Charles F.",
    title = "{A Survey of General Relativistic Magnetohydrodynamic Models for Black Hole Accretion Systems}",
    eprint = "2411.12647",
    archivePrefix = "arXiv",
    primaryClass = "astro-ph.HE",
    doi = "10.3847/1538-4365/adaea6",
    journal = "Astrophys. J. Suppl.",
    volume = "277",
    number = "1",
    pages = "16",
    year = "2025"
}

@article{Hou,
    author = "Hou, Yehui and Zhang, Zhenyu and Guo, Minyong and Chen, Bin",
    title = "{A new analytical model of magnetofluids surrounding rotating black holes}",
    eprint = "2309.13304",
    archivePrefix = "arXiv",
    primaryClass = "gr-qc",
    doi = "10.1088/1475-7516/2024/02/030",
    journal = "JCAP",
    volume = "02",
    pages = "030",
    year = "2024"
}

@article{Zhang,
    author = "Zhang, Zhenyu and Hou, Yehui and Guo, Minyong and Chen, Bin",
    title = "{Imaging thick accretion disks and jets surrounding black holes}",
    eprint = "2401.14794",
    archivePrefix = "arXiv",
    primaryClass = "astro-ph.HE",
    doi = "10.1088/1475-7516/2024/05/032",
    journal = "JCAP",
    volume = "05",
    pages = "032",
    year = "2024"
}

@article{Yuan:2014gma,
    author = "Yuan, Feng and Narayan, Ramesh",
    title = "{Hot Accretion Flows Around Black Holes}",
    eprint = "1401.0586",
    archivePrefix = "arXiv",
    primaryClass = "astro-ph.HE",
    doi = "10.1146/annurev-astro-082812-141003",
    journal = "Ann. Rev. Astron. Astrophys.",
    volume = "52",
    pages = "529--588",
    year = "2014"
}

@article{EventHorizonTelescope:2019pgp,
    author = "Akiyama, Kazunori and others",
    collaboration = "Event Horizon Telescope",
    title = "{First M87 Event Horizon Telescope Results. V. Physical Origin of the Asymmetric Ring}",
    eprint = "1906.11242",
    archivePrefix = "arXiv",
    primaryClass = "astro-ph.GA",
    doi = "10.3847/2041-8213/ab0f43",
    journal = "Astrophys. J. Lett.",
    volume = "875",
    number = "1",
    pages = "L5",
    year = "2019"
}

@article{EventHorizonTelescope:2022urf,
    author = "Akiyama, Kazunori and others",
    collaboration = "Event Horizon Telescope",
    title = "{First Sagittarius A* Event Horizon Telescope Results. V. Testing Astrophysical Models of the Galactic Center Black Hole}",
    eprint = "2311.09478",
    archivePrefix = "arXiv",
    primaryClass = "astro-ph.HE",
    reportNumber = "FERMILAB-PUB-22-419-PPD",
    doi = "10.3847/2041-8213/ac6672",
    journal = "Astrophys. J. Lett.",
    volume = "930",
    number = "2",
    pages = "L16",
    year = "2022"
}

@article{Ozel:2021ayr,
    author = "Ozel, Feryal and Psaltis, Dimitrios and Younsi, Ziri",
    title = "{Black Hole Images as Tests of General Relativity: Effects of Plasma Physics}",
    eprint = "2111.01123",
    archivePrefix = "arXiv",
    primaryClass = "astro-ph.HE",
    doi = "10.3847/1538-4357/ac9fcb",
    journal = "Astrophys. J.",
    volume = "941",
    number = "1",
    pages = "88",
    year = "2022"
}

@article{Younsi:2021dxe,
    author = {Younsi, Ziri and Psaltis, Dimitrios and {\"O}zel, Feryal},
    title = "{Black Hole Images as Tests of General Relativity: Effects of Spacetime Geometry}",
    eprint = "2111.01752",
    archivePrefix = "arXiv",
    primaryClass = "astro-ph.HE",
    doi = "10.3847/1538-4357/aca58a",
    journal = "Astrophys. J.",
    volume = "942",
    number = "1",
    pages = "47",
    year = "2023"
}

@article{Vincent:2022fwj,
    author = "Vincent, Frederic H. and Gralla, Samuel E. and Lupsasca, Alexandru and Wielgus, Maciek",
    title = "{Images and photon ring signatures of thick disks around black holes}",
    eprint = "2206.12066",
    archivePrefix = "arXiv",
    primaryClass = "astro-ph.HE",
    doi = "10.1051/0004-6361/202244339",
    journal = "Astron. Astrophys.",
    volume = "667",
    pages = "A170",
    year = "2022"
}

@article{Gralla:2020srx,
    author = "Gralla, Samuel E. and Lupsasca, Alexandru and Marrone, Daniel P.",
    title = "{The shape of the black hole photon ring: A precise test of strong-field general relativity}",
    eprint = "2008.03879",
    archivePrefix = "arXiv",
    primaryClass = "gr-qc",
    doi = "10.1103/PhysRevD.102.124004",
    journal = "Phys. Rev. D",
    volume = "102",
    number = "12",
    pages = "124004",
    year = "2020"
}

@article{Staelens:2023jgr,
    author = {Staelens, Seppe and Mayerson, Daniel R. and Bacchini, Fabio and Ripperda, Bart and K{\"u}chler, Lorenzo},
    title = "{Black hole photon rings beyond general relativity}",
    eprint = "2303.02111",
    archivePrefix = "arXiv",
    primaryClass = "gr-qc",
    doi = "10.1103/PhysRevD.107.124026",
    journal = "Phys. Rev. D",
    volume = "107",
    number = "12",
    pages = "124026",
    year = "2023"
}

@article{Johnson:2019ljv,
    author = "Johnson, Michael D. and others",
    title = "{Universal interferometric signatures of a black hole{\textquoteright}s photon ring}",
    eprint = "1907.04329",
    archivePrefix = "arXiv",
    primaryClass = "astro-ph.IM",
    doi = "10.1126/sciadv.aaz1310",
    journal = "Sci. Adv.",
    volume = "6",
    number = "12",
    pages = "eaaz1310",
    year = "2020"
}

@article{Gralla:2019xty,
    author = "Gralla, Samuel E. and Holz, Daniel E. and Wald, Robert M.",
    title = "{Black Hole Shadows, Photon Rings, and Lensing Rings}",
    eprint = "1906.00873",
    archivePrefix = "arXiv",
    primaryClass = "astro-ph.HE",
    doi = "10.1103/PhysRevD.100.024018",
    journal = "Phys. Rev. D",
    volume = "100",
    number = "2",
    pages = "024018",
    year = "2019"
}

@article{EventHorizonTelescope:2022xqj,
    author = "Akiyama, Kazunori and others",
    collaboration = "Event Horizon Telescope",
    title = "{First Sagittarius A* Event Horizon Telescope Results. VI. Testing the Black Hole Metric}",
    eprint = "2311.09484",
    archivePrefix = "arXiv",
    primaryClass = "astro-ph.HE",
    reportNumber = "FERMILAB-PUB-22-422-PPD",
    doi = "10.3847/2041-8213/ac6756",
    journal = "Astrophys. J. Lett.",
    volume = "930",
    number = "2",
    pages = "L17",
    year = "2022"
}

@article{EventHorizonTelescope:2019ggy,
    author = "Akiyama, Kazunori and others",
    collaboration = "Event Horizon Telescope",
    title = "{First M87 Event Horizon Telescope Results. VI. The Shadow and Mass of the Central Black Hole}",
    eprint = "1906.11243",
    archivePrefix = "arXiv",
    primaryClass = "astro-ph.GA",
    doi = "10.3847/2041-8213/ab1141",
    journal = "Astrophys. J. Lett.",
    volume = "875",
    number = "1",
    pages = "L6",
    year = "2019"
}

@article{EventHorizonTelescope:2019dse,
    author = "Akiyama, Kazunori and others",
    collaboration = "Event Horizon Telescope",
    title = "{First M87 Event Horizon Telescope Results. I. The Shadow of the Supermassive Black Hole}",
    eprint = "1906.11238",
    archivePrefix = "arXiv",
    primaryClass = "astro-ph.GA",
    doi = "10.3847/2041-8213/ab0ec7",
    journal = "Astrophys. J. Lett.",
    volume = "875",
    pages = "L1",
    year = "2019"
}

@article{EventHorizonTelescope:2022wkp,
    author = "Akiyama, Kazunori and others",
    collaboration = "Event Horizon Telescope",
    title = "{First Sagittarius A* Event Horizon Telescope Results. I. The Shadow of the Supermassive Black Hole in the Center of the Milky Way}",
    eprint = "2311.08680",
    archivePrefix = "arXiv",
    primaryClass = "astro-ph.HE",
    doi = "10.3847/2041-8213/ac6674",
    journal = "Astrophys. J. Lett.",
    volume = "930",
    number = "2",
    pages = "L12",
    year = "2022"
}

@misc{Li:2026hpw,
    author = "Li, Dongjun and Hu, Jierui and Yunes, Nicol{\'a}s",
    title = "{One Method to Find Them All: Analytic Black Holes beyond Einstein}",
    eprint = "2610.37515",
    archivePrefix = "arXiv",
    primaryClass = "gr-qc",
    month = "10",
    year = "2026"
}

@misc{Hu:2026ute,
    author = "Hu, Jierui and Li, Dongjun and Yunes, Nicol{\'a}s",
    title = "{Analytic Metric for Rotating Black Holes in Higher-Derivative Gravity}",
    eprint = "2610.02004",
    archivePrefix = "arXiv",
    primaryClass = "gr-qc",
    month = "10",
    year = "2026"
}

@misc{Li:2026rkf,
    author = "Li, Dongjun and Yunes, Nicol{\'a}s",
    title = "{Metric Reconstruction for Generic Black-Hole Perturbations}",
    eprint = "2605.11080",
    archivePrefix = "arXiv",
    primaryClass = "gr-qc",
    month = "5",
    year = "2026"
}

@article{Donoghue:1994dn,
    author = "Donoghue, John F.",
    title = "{General relativity as an effective field theory: The leading quantum corrections}",
    eprint = "gr-qc/9405057",
    archivePrefix = "arXiv",
    reportNumber = "UMHEP-408",
    doi = "10.1103/PhysRevD.50.3874",
    journal = "Phys. Rev. D",
    volume = "50",
    pages = "3874--3888",
    year = "1994"
}

@article{Burgess:2003jk,
    author = "Burgess, C. P.",
    title = "{Quantum gravity in everyday life: General relativity as an effective field theory}",
    eprint = "gr-qc/0311082",
    archivePrefix = "arXiv",
    doi = "10.12942/lrr-2004-5",
    journal = "Living Rev. Rel.",
    volume = "7",
    pages = "5--56",
    year = "2004"
}

@article{Cano:2019ore,
    author = "Cano, Pablo A. and Ruip{\'e}rez, Alejandro",
    title = "{Leading higher-derivative corrections to Kerr geometry}",
    eprint = "1901.01315",
    archivePrefix = "arXiv",
    primaryClass = "gr-qc",
    reportNumber = "IFT-UAM/CSIC-19-2",
    doi = "10.1007/JHEP05(2019)189",
    journal = "JHEP",
    volume = "05",
    pages = "189",
    year = "2019",
    note = "[Erratum: JHEP 03, 187 (2020)]"
}

@article{Burger:2019wkq,
    author = "Burger, Daniel J. and Emond, William T. and Moynihan, Nathan",
    title = "{Rotating Black Holes in Cubic Gravity}",
    eprint = "1910.11618",
    archivePrefix = "arXiv",
    primaryClass = "hep-th",
    doi = "10.1103/PhysRevD.101.084009",
    journal = "Phys. Rev. D",
    volume = "101",
    number = "8",
    pages = "084009",
    year = "2020"
}

@article{Lam:2025fzi,
    author = "Lam, Kelvin Ka-Ho and Chung, Adrian Ka-Wai and Yunes, Nicol{\'a}s",
    title = "{Analytic and accurate approximate metrics for black holes with arbitrary rotation in beyond-Einstein gravity using spectral methods}",
    eprint = "2510.05208",
    archivePrefix = "arXiv",
    primaryClass = "gr-qc",
    doi = "10.1103/txxb-z8bx",
    journal = "Phys. Rev. D",
    volume = "113",
    number = "2",
    pages = "024030",
    year = "2026"
}

@article{Teukolsky:1973ha,
    author = "Teukolsky, Saul A.",
    title = "{Perturbations of a rotating black hole. 1. Fundamental equations for gravitational electromagnetic and neutrino field perturbations}",
    doi = "10.1086/152444",
    journal = "Astrophys. J.",
    volume = "185",
    pages = "635--647",
    year = "1973"
}

@article{EventHorizonTelescope:2020qrl,
    author = "Psaltis, Dimitrios and others",
    collaboration = "Event Horizon Telescope",
    title = "{Gravitational Test Beyond the First Post-Newtonian Order with the Shadow of the M87 Black Hole}",
    eprint = "2010.01055",
    archivePrefix = "arXiv",
    primaryClass = "gr-qc",
    doi = "10.1103/PhysRevLett.125.141104",
    journal = "Phys. Rev. Lett.",
    volume = "125",
    number = "14",
    pages = "141104",
    year = "2020"
}

@article{Mizuno:2018lxz,
    author = "Mizuno, Yosuke and Younsi, Ziri and Fromm, Christian M. and Porth, Oliver and De Laurentis, Mariafelicia and Olivares, Hector and Falcke, Heino and Kramer, Michael and Rezzolla, Luciano",
    title = "{The Current Ability to Test Theories of Gravity with Black Hole Shadows}",
    eprint = "1804.05812",
    archivePrefix = "arXiv",
    primaryClass = "astro-ph.GA",
    doi = "10.1038/s41550-018-0449-5",
    journal = "Nature Astron.",
    volume = "2",
    number = "7",
    pages = "585--590",
    year = "2018"
}

@article{Uniyal:2025uvc,
    author = "Uniyal, Akhil and Dihingia, Indu K. and Mizuno, Yosuke and Rezzolla, Luciano",
    title = "{The future ability to test theories of gravity with black-hole shadows}",
    eprint = "2511.03789",
    archivePrefix = "arXiv",
    primaryClass = "gr-qc",
    doi = "10.1038/s41550-025-02695-4",
    journal = "Nature Astron.",
    volume = "1",
    pages = "8",
    year = "2025"
}

@article{Janssen:2025rbl,
    author = "Janssen, M. and Chan, C. -k. and Davelaar, J. and Wielgus, M.",
    title = "{Deep learning inference with the Event Horizon Telescope - II. The ZINGULARITY framework for Bayesian artificial neural networks}",
    eprint = "2506.13875",
    archivePrefix = "arXiv",
    primaryClass = "astro-ph.IM",
    doi = "10.1051/0004-6361/202553785",
    journal = "Astron. Astrophys.",
    volume = "698",
    pages = "A61",
    year = "2025"
}

@article{Allahyari:2025bvf,
    author = "Allahyari, Alireza and Ma, Liang and Mukohyama, Shinji and Pang, Yi",
    title = "{Constraining cubic curvature corrections to general relativity with quasi-periodic oscillations}",
    eprint = "2506.22548",
    archivePrefix = "arXiv",
    primaryClass = "gr-qc",
    reportNumber = "YITP-25-92, IPMU25-0031",
    doi = "10.1088/1475-7516/2025/11/011",
    journal = "JCAP",
    volume = "11",
    pages = "011",
    year = "2025"
}

@misc{Zhu:2026dyu,
    author = "Zhu, Tao",
    title = "{Improved constraints on higher-derivative effective field theory extensions of general relativity with GW230627{\_}015337}",
    eprint = "2610.36728",
    archivePrefix = "arXiv",
    primaryClass = "gr-qc",
    month = "10",
    year = "2026"
}

@article{LIGOScientific:2025slb,
    author = "Abac, A. G. and others",
    collaboration = "LIGO Scientific, VIRGO, KAGRA",
    title = "{GWTC-4.0: Updating the Gravitational-Wave Transient Catalog with Observations from the First Part of the Fourth LIGO-Virgo-KAGRA Observing Run}",
    eprint = "2508.18082",
    archivePrefix = "arXiv",
    primaryClass = "gr-qc",
    reportNumber = "LIGO-P2400386",
    doi = "10.3847/2041-8213/ae2c74",
    journal = "Astrophys. J. Lett.",
    volume = "1004",
    number = "2",
    pages = "L22",
    year = "2026"
}

@article{Beer:2001cg,
    author = "Beer, Martin E. and Podsiadlowski, Philipp",
    title = "{The quiescent light curve and evolutionary state of gro j1655-40}",
    eprint = "astro-ph/0109136",
    archivePrefix = "arXiv",
    doi = "10.1046/j.1365-8711.2002.05189.x",
    journal = "Mon. Not. Roy. Astron. Soc.",
    volume = "331",
    pages = "351",
    year = "2002"
}

@misc{Allahyari:2026kfx,
    author = "Allahyari, Alireza and Mukohyama, Shinji and Pang, Yi",
    title = "{Cubic Curvature Deformations to the Kerr Black Hole Shadow}",
    eprint = "2611.15876",
    archivePrefix = "arXiv",
    primaryClass = "gr-qc",
    reportNumber = "RESCEU-31/26, YITP-26-162, IPMU26-0039, USTC-ICTS/PCFT-26-82",
    month = "11",
    year = "2026"
}

@article{Wan:2026xzs,
    author = "Wan, Qian and Hou, Yehui and Huang, Yang and Li, Peng-Cheng and Guo, Minyong and Chen, Bin",
    title = "{Distorting Kerr images with parity-odd scalar hair}",
    eprint = "2605.28376",
    archivePrefix = "arXiv",
    primaryClass = "gr-qc",
    doi = "10.1103/f3wb-bv6m",
    journal = "Phys. Rev. D",
    volume = "114",
    number = "8",
    pages = "084012",
    year = "2026"
}

@article{Wan:2025gbm,
    author = "Wan, Qian and Hou, Yehui and Guo, Minyong",
    title = "{Probing the scalar hair of rotating Horndeski black holes through thick disk images}",
    eprint = "2512.00917",
    archivePrefix = "arXiv",
    primaryClass = "gr-qc",
    doi = "10.1103/zjtb-3dyz",
    journal = "Phys. Rev. D",
    volume = "113",
    number = "8",
    pages = "083023",
    year = "2026"
}

@article{Wang:2025qpv,
    author = "Wang, Xinyu and Ye, Huan and Zeng, Xiao-Xiong",
    title = "{Imaging and polarization patterns of various thick disks around Kerr-MOG black holes}",
    eprint = "2511.09379",
    archivePrefix = "arXiv",
    primaryClass = "gr-qc",
    doi = "10.1088/1475-7516/2026/05/057",
    journal = "JCAP",
    volume = "05",
    pages = "057",
    year = "2026"
}

@article{Li:2025awg,
    author = "Li, Guo-Ping and Wu, Meng-Qi and He, Ke-Jian and Jiang, Qing-Quan",
    title = "{Observational features of massive boson stars with thin disk accretion}",
    eprint = "2505.14734",
    archivePrefix = "arXiv",
    primaryClass = "gr-qc",
    doi = "10.1103/yq27-3z22",
    journal = "Phys. Rev. D",
    volume = "113",
    number = "4",
    pages = "043009",
    year = "2026"
}

@article{Zhao:2025nwi,
    author = "Zhao, Meng-Die and Wang, Yu-Yan and He, Ke-Jian and Li, Guo-Ping",
    title = "{Probing observable features of Lorentz violation in low-energy Ho{\v{r}}ava gravity with accretion disk images of black hole}",
    eprint = "2511.23117",
    archivePrefix = "arXiv",
    primaryClass = "gr-qc",
    doi = "10.1140/epjc/s10052-026-15545-y",
    journal = "Eur. Phys. J. C",
    volume = "86",
    number = "4",
    pages = "329",
    year = "2026"
}

@article{He:2025qmq,
    author = "He, Ke-Jian and Li, Guo-Ping and Yang, Chen-Yu and Zeng, Xiao-Xiong",
    title = "{The observation image of a soliton boson star illuminated by various accretions}",
    eprint = "2502.16623",
    archivePrefix = "arXiv",
    primaryClass = "gr-qc",
    doi = "10.1088/1475-7516/2025/10/003",
    journal = "JCAP",
    volume = "10",
    pages = "003",
    year = "2025"
}

@article{Zhang:2024jrw,
    author = "Zhang, Zelin and Chen, Songbai and Jing, Jiliang",
    title = "{Images of Kerr-MOG black holes surrounded by geometrically thick magnetized equilibrium tori}",
    eprint = "2404.12223",
    archivePrefix = "arXiv",
    primaryClass = "gr-qc",
    doi = "10.1088/1475-7516/2024/09/027",
    journal = "JCAP",
    volume = "09",
    pages = "027",
    year = "2024"
}

@misc{Yan:2026gom,
    author = "Yan, Hao-Peng and Li, Xiang-Qian and Yue, Xiao-Jun",
    title = "{Finite-Distance Imaging of Relativistic Equilibrium Tori around Genuine Kerr--Bertotti--Robinson Black Holes}",
    eprint = "2610.34331",
    archivePrefix = "arXiv",
    primaryClass = "gr-qc",
    month = "10",
    year = "2026"
}

@article{Hu:2026zpn,
    author = "Hu, Shiyang and Li, Dan and Deng, Chen and He, Kejian and He, Guansheng",
    title = "{Construction of an analytic multi-component accretion environment and its application to Kerr black hole imaging}",
    eprint = "2608.08520",
    archivePrefix = "arXiv",
    primaryClass = "gr-qc",
    doi = "10.1140/epjc/s10052-026-16645-5",
    journal = "Eur. Phys. J. C",
    volume = "86",
    number = "11",
    pages = "1361",
    year = "2026"
}

@article{Li:2026lca,
    author = "Li, Xin and Guo, Sen and Wang, Pei and Liang, En-Wei and Deng, Huan and Liang, Yu and Zeng, Xiao-Xiong and Lin, Kai and Jiang, Qing-Quan",
    title = "{Polarized radiative transfer of Kerr{\textendash}Newman black hole}",
    eprint = "2601.14785",
    archivePrefix = "arXiv",
    primaryClass = "gr-qc",
    doi = "10.1140/epjc/s10052-026-15683-3",
    journal = "Eur. Phys. J. C",
    volume = "86",
    number = "5",
    pages = "461",
    year = "2026"
}

@misc{Yang:2026erj,
    author = "Yang, Chaoyi and Khera, Neev and Li, Dongjun and Yang, Huan",
    title = "{Modified Teukolsky Formalism for Extreme Mass-Ratio Inspirals in Higher-Derivative Gravity}",
    eprint = "2606.09766",
    archivePrefix = "arXiv",
    primaryClass = "gr-qc",
    year = "2026"
}

@misc{Yang:2026csy,
    author = "Yang, Chaoyi and Khera, Neev and Li, Dongjun and Yang, Huan",
    title = "{From the Test-Mass Limit to Binary Black-Hole Waveforms in Higher-Derivative Gravity}",
    eprint = "2609.11726",
    archivePrefix = "arXiv",
    primaryClass = "gr-qc",
    year = "2026"
}

\end{document}